\documentclass{article}

\usepackage{arxiv}

\newsavebox{\simfigbox}

\usepackage[utf8]{inputenc}
\usepackage[T1]{fontenc}
\usepackage[english]{babel}

\usepackage[dvipsnames]{xcolor}
\usepackage{colortbl}

\usepackage{adjustbox}

\usepackage{amsmath}
\usepackage{amssymb}
\usepackage{amsfonts}
\usepackage{mathtools}
\usepackage{amsthm}
\usepackage{bigints}
\usepackage{nicefrac}
\usepackage{xfrac}
\usepackage{booktabs}
\usepackage{pgfplotstable}
\usepackage{float}

\pgfplotsset{compat=1.18}

\pgfplotstableset{
  applicationtable/.style={
    col sep=comma,
    string type,
    columns={method,WR,conf_low,conf_high,p_value},
    columns/method/.style={
      column name=Method,
      column type=l
    },
    columns/WR/.style={
      column name=WR,
      column type=r,
      string type=false,
      fixed,
      fixed zerofill,
      precision=3
    },
    columns/conf_low/.style={
      column name=Lower,
      column type=r,
      string type=false,
      fixed,
      fixed zerofill,
      precision=3
    },
    columns/conf_high/.style={
      column name=Upper,
      column type=r,
      string type=false,
      fixed,
      fixed zerofill,
      precision=3
    },
    columns/p_value/.style={
      column name={$p$-value},
      column type=r,
      string type=false,
      sci,
      precision=2
    },
    every head row/.style={
      before row=\toprule,
      after row=\midrule
    },
    every last row/.style={
      after row=\bottomrule
    }
  }
}

\usepackage{array}
\usepackage{booktabs}
\usepackage{float}
\usepackage{graphicx}
\usepackage{tikz-cd}

\usepackage{enumitem}
\usepackage[tight]{minitoc}

\usepackage{natbib}

\usepackage{xr-hyper}
\usepackage{hyperref}
\usepackage{doi}

\usepackage{microtype}

\usepackage[most]{tcolorbox}

\newtcbtheorem[
  number within=section
]{example}{Example}{
  enhanced,
  breakable,
  colback=blue!5,
  colframe=blue!65!black,
  colbacktitle=blue!65!black,
  coltitle=white,
  fonttitle=\bfseries,
  boxrule=0.8pt,
  arc=2pt,
  left=8pt,
  right=8pt,
  top=6pt,
  bottom=6pt
}{ex}

\title{Co-Priority Win Statistics}

\author{ \href{https://orcid.org/0000-0002-3629-9337}{\includegraphics[scale=0.06]{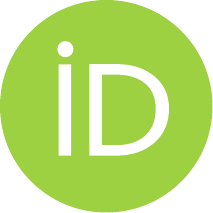}\hspace{1mm}Konnor Herbst}\\
	Department of Biostatistics and Bioinformatics\\
    \& Duke Clinical Research Institute,\\
	Duke University\\
	Durham, North Carolina 27701 USA \\
	\texttt{konnor.herbst@duke.edu} \\
	\And
    \href{https://orcid.org/0000-0003-0988-3439}{\includegraphics[scale=0.06]{orcid.pdf}\hspace{1mm}Huiman Barnhart}\\
	Department of Biostatistics and Bioinformatics\\
    \& Duke Clinical Research Institute,\\
	Duke University\\
	Durham, North Carolina 27701 USA \\
    \And
	\href{https://orcid.org/0000-0002-0271-5400}{\includegraphics[scale=0.06]{orcid.pdf}\hspace{1mm}Roland A. Matsouaka}\\
	Department of Biostatistics and Bioinformatics\\
    \& Duke Clinical Research Institute,\\
	Duke University\\
	Durham, North Carolina 27701 USA \\
}
\renewcommand{\shorttitle}{Co-Priority Win Statistics}

\hypersetup{
pdftitle={Co-Priority Win Statistics},
pdfsubject={q-bio.NC, q-bio.QM},
pdfauthor={Konnor Herbst, Huiman Barnhart, Roland Matsouaka},
pdfkeywords={win ratio, win statistics, hierarchical endpoints, prioritized endpoints, clinical trials, generalized pairwise comparison},
}

\begin{document}
\maketitle

\begin{abstract}

Standard win statistics compare treated and control patients according to a strict hierarchy of endpoints ordered by clinical priority. Such an ordering may be difficult to justify when endpoints share the same priority, as with co-primary or co-secondary outcomes. We propose a blockwise extension that groups endpoints by priority. Blocks may be prespecified trial-wide or constructed for each pair by reconciling patients’ preferences. Comparisons proceed from higher- to lower-priority blocks. Within each block, a prespecified rule evaluates the endpoints together to determine how much of the comparison favors each patient. Only the remaining portion passes to the next block. Any portion left after the final block counts toward a tie. This framework includes rotation win statistics and allows alternative rules for evaluating the preference-based blocks used in Patient-Ranked Order of Function (PROOF). Expected pairwise contributions define net benefit, win ratio, win odds, and desirability of outcome ranking (DOOR). We construct two-sample U-statistic estimators and derive large-sample inference. Simulation studies assess finite-sample performance and show how rule choice affects population treatment summaries. Applications to two randomized clinical trials illustrate the proposed framework.

\end{abstract}

\vspace{.5in}


\maketitle

\onecolumn

\section{Introduction}

In trials with multiple clinically distinct outcomes, a conventional composite
may obscure their relative importance \citep{ferreira2007composite}. CASTLE-AF,
for example, combined death and hospitalization among patients with atrial
fibrillation and heart failure \citep{marrouche2018catheter}. An early
hospitalization determines time to first event even if death follows. Fewer
hospitalizations can therefore drive a composite benefit without a corresponding
mortality benefit.

Hierarchical approaches address this limitation by comparing
patients according to a prespecified priority ordering
\citep{finkelstein1999combining,buyse2010generalized,pocock2012win}.
In standard win-statistic methods, each treated patient is
compared with each control patient, beginning with the
highest-priority endpoint. If that comparison is tied, the next endpoint is considered. The first decisive
comparison determines a treatment win or loss according to which
patient has the preferable outcome; if no endpoint is decisive,
the pair is tied. The win ratio, win odds, and net benefit summarize the
resulting win, loss, and tie probabilities \citep{brunner2021win,dong2023complement}.
The desirability of outcome ranking (DOOR) probability equals the win probability plus half the tie
probability \citep{EvansDOORciv495,barnhart2025sample}.

This strict endpoint-by-endpoint hierarchy can be too restrictive
when several endpoints share the same clinical priority. Such
situations arise with co-primary or co-secondary endpoints,
where multiple dimensions of treatment benefit may need to be
assessed jointly, such as cognition and daily functioning in
Alzheimer's disease or pain and associated symptoms in migraine
\citep{offen2007multiple,fda2022multiple}. Under a strict
hierarchy, however, the pairwise result can depend on an
ordering of these endpoints that lacks clinical justification
\citep{ajufo2023fallacies,butler2024win,mou2025integrating,li2026worstcase}.

We extend hierarchical win statistics by organizing endpoints into ordered
\emph{priority blocks}. Comparisons proceed from the highest-priority block down
the hierarchy. At each step, a prespecified rule jointly evaluates the endpoints
in that block, which we call \emph{co-priority endpoints}. Co-primary endpoints
might occupy the first block and co-secondary endpoints the next. A strict
hierarchy arises when every block contains one endpoint.

Three operations define a \emph{comparison method}. \emph{Block formation}
specifies the ordered groups trial-wide or constructs them for each pair from
the patients' preferences. \emph{Within-block evaluation} determines the
portions of the incoming comparison assigned to wins and losses. \emph{Propagation across blocks} retains the win and
loss contributions and passes only the remaining portion to the next block. An
optional terminal block can evaluate all endpoints once more. Any portion
remaining after the final block contributes to a tie.

We develop six rules that treat co-priority endpoints symmetrically. Some assign
the entire incoming contribution to one category, and others divide it among
categories. Particular choices of blocks and rules lead to rotation win
statistics \citep{mou2025integrating} and Patient-Ranked Order of Function
(PROOF) \citep{vanEijk2022PROOF,Lu2022Composite}. The expected pairwise
contributions define the win ratio, win odds, net benefit and DOOR. We derive two-sample U-statistic estimators and
large-sample inference, assess their performance in simulations, and examine how
the rules affect treatment comparisons in two clinical trials.

\section{Background and Notation}

Consider a two-arm trial with independent treatment and control
samples of sizes $N_T$ and $N_C$, respectively, and $M$ endpoints
collected for each patient.

\subsection{Strict Hierarchies and Win Statistics}\label{sec:win_statistics}

Standard win statistics compare patients according to a strict
hierarchy of endpoints. Write
$\mathbf Y^A\coloneqq(Y_1^A,\ldots,Y_M^A)$,
with endpoints ordered from highest to lowest priority,
where $A\in\{T,C\}$. For a treated--control pair $(i,j)$,
define the endpoint-specific comparison
$\phi_{m,ij}\coloneqq\phi_m(Y_{im}^T,Y_{jm}^C)$,
which equals $+1$ if treatment is favored, $-1$ if
control is favored, and $0$ if tied.
The strict-hierarchy kernel returns the first nonzero
comparison in priority order, or zero if none is decisive
\citep{buyse2010generalized,pocock2012win}:
\[
R_{ij,m}
\coloneqq
\prod_{v<m}\mathbf1\{\phi_{v,ij}=0\},
\qquad
\phi(\mathbf Y_i^T,\mathbf Y_j^C)
\coloneqq
\sum_{m=1}^M R_{ij,m}\phi_{m,ij},
\]
where the empty product gives $R_{ij,1}=1$.
Thus, $R_{ij,m}=1$ when all preceding endpoint comparisons equal zero. The first decisive comparison determines
the pair's win or loss, and lower-priority endpoints
cannot overturn that result.

The resulting pairwise win, loss, and tie indicators are
\[
\begin{aligned}
W_{ij}
&\coloneqq
\mathbf1\{\phi(\mathbf Y_i^T,\mathbf Y_j^C)=+1\},\\
L_{ij}
&\coloneqq
\mathbf1\{\phi(\mathbf Y_i^T,\mathbf Y_j^C)=-1\},\\
T_{ij}
&\coloneqq 1-W_{ij}-L_{ij}.
\end{aligned}
\]
Their expectations for independently drawn treated and
control patients define the population probabilities
\[
p_{Win}=\mathbb E(W_{ij}),
\qquad
p_{Loss}=\mathbb E(L_{ij}),
\qquad
p_{Tie}=\mathbb E(T_{ij}).
\]
Averaging the corresponding indicators over the observed
pairs estimates these probabilities:
\[
\widehat n_{Win}=\sum_{i,j}W_{ij},
\qquad
\widehat n_{Loss}=\sum_{i,j}L_{ij},
\qquad
\widehat n_{Tie}=\sum_{i,j}T_{ij},
\]
\[
\widehat p_c
=\frac{\widehat n_c}{N_TN_C},
\qquad c\in\{Win,Loss,Tie\},
\]
where $\sum_{i,j}$ runs over all $N_TN_C$
treated--control pairs. Each pair belongs to exactly
one category, so both the population probabilities
and their empirical counterparts sum to one.

These probabilities determine the standard treatment
summaries: net benefit, win ratio, win odds, and
desirability of outcome ranking (DOOR),
\begin{align}
\mathrm{NB}
&\coloneqq p_{Win}-p_{Loss},
\label{eq:standard_summaries1}\\
\mathrm{WR}
&\coloneqq \frac{p_{Win}}{p_{Loss}},
\label{eq:standard_summaries2}\\
\mathrm{WO}
&\coloneqq
\frac{p_{Win}+p_{Tie}/2}{p_{Loss}+p_{Tie}/2},
\label{eq:standard_summaries3}\\
\mathrm{DOOR}
&\coloneqq p_{Win}+\frac{p_{Tie}}{2}
=\frac{1+\mathrm{NB}}{2}.
\label{eq:standard_summaries4}
\end{align}
The ratios require positive denominators. Net benefit
measures the absolute difference between win and loss
probabilities, whereas the win ratio compares them on a
relative scale. Win odds adds half the tie probability
to each before forming their ratio
\citep{buyse2010generalized,brunner2021win,dong2023complement}.
DOOR is the win probability plus half the tie probability;
\citet{barnhart2025sample} extended this framework from a
single ordinal endpoint to multiple hierarchically ordered
endpoints.

Plug-in estimators substitute $\widehat p_c$ for $p_c$.
The empirical proportions are two-sample U-statistics,
whose inference accounts for dependence among comparisons
sharing a participant. Their joint central limit theorem
and delta-method inference for the summaries are the
indicator-kernel special case of Section~\ref{sec:inference}.

\subsection{Priority Blocks and Co-Priority Endpoints}
\label{sec:blockwise_endpoints}

Block formation groups the endpoints that will be evaluated together and orders those groups by clinical priority.

Formally, we partition the indices of the $M$ endpoints
into $B\leq M$ ordered, nonempty \emph{priority blocks},
\[
\mathcal G=(\mathcal G_1,\ldots,\mathcal G_B),
\qquad
\bigcup_{b=1}^B\mathcal G_b=\{1,\ldots,M\},
\]
where the blocks are mutually disjoint. Every endpoint
in an earlier block takes priority over every endpoint
in a later block, but no strict ordering is imposed
within a block. We refer to endpoints in the same block
as \emph{co-priority endpoints} and write
$m_b=|\mathcal G_b|$ for the number of endpoints in
block $b$. When every block contains a single endpoint,
$B=M$, recovering the strict hierarchy of
Section~\ref{sec:win_statistics}.

The next two methods illustrate trial-wide blocks and blocks formed from
the priorities reported by the two patients in a pair.

\subsection{Rotation Win Statistics}
\label{sec:rotation_win_statistics}

Given a trial-wide block structure $\mathcal G=(\mathcal G_1,\ldots, \mathcal
G_B)$ with $m_b$ endpoints in block $b$, rotation win
statistics keep the blocks in their specified order and permute
the endpoints within each block \citep{mou2025integrating}. This
gives
\[
K=\prod_{b=1}^B m_b!
\]
strict hierarchies, called \emph{rotations}. Each endpoint appears
equally often in each position within its block. If every block is
a singleton, $K=1$ and the method reduces to standard win statistics.

Under each rotation, the strict-hierarchy kernel classifies each pair as a win,
loss, or tie. A pair's contribution to each category is the fraction of
rotations yielding that result. For example, if a pair reaches a two-endpoint
block with one comparison favoring each patient, half the rotations place
each patient's favorable endpoint first. The pair therefore contributes
one-half to wins and one-half to losses.

Averaging these contributions over independently drawn treated and
control patients gives the population win, loss, and tie
probabilities. Let $p_c^{(k)}$ denote the probability of result
$c\in\{Win,Loss,Tie\}$ under rotation $k$. Then
\[
p_c^{\mathrm{rot}}
\coloneqq \frac{1}{K}\sum_{k=1}^K p_c^{(k)}
\]
is the probability of result $c$ when a rotation is drawn uniformly
and independently of the patient pair. The rotation win ratio, net
benefit, and win odds are
\begin{align}
\mathrm{RWR}
&\coloneqq
\frac{p_{Win}^{\mathrm{rot}}}{p_{Loss}^{\mathrm{rot}}},\\
\mathrm{RNB}
&\coloneqq
p_{Win}^{\mathrm{rot}}-p_{Loss}^{\mathrm{rot}},\\
\mathrm{RWO}
&\coloneqq
\frac{p_{Win}^{\mathrm{rot}}+p_{Tie}^{\mathrm{rot}}/2}
     {p_{Loss}^{\mathrm{rot}}+p_{Tie}^{\mathrm{rot}}/2}.
\end{align}
Thus, the RWR averages the win and loss probabilities separately
before taking their ratio. For estimation details, see \citet{mou2025integrating}.

The blockwise ROT rule in equation~\eqref{eq:rotation_rule} recovers these
contributions without enumerating the rotations.

\subsection{Patient-Ranked Order of Function (PROOF)}
\label{sec:proof}

In PROOF, the block structure itself depends on the two patients
being compared \citep{vanEijk2022PROOF,Lu2022Composite}. Originally
developed for amyotrophic lateral sclerosis (ALS), PROOF asks each
patient to rank the bulbar, fine motor, gross motor, and respiratory
domains of the ALS Functional Rating Scale--Revised (ALSFRS-R) by
importance. Each domain is scored from 0 to 12, with higher scores
indicating better function. The rankings determine which domains
are compared together and in what order. The scores determine
which patient, if either, is favored.

For strict rankings, compare the sets of each patient's top $k$ remaining
domains, starting with $k=1$. The first $k$ for which the sets coincide defines
the next block. Remove its domains and repeat with the remaining rankings in
their original order. A match always exists because the full remaining sets
coincide. The result is the finest common coarsening of the rankings. Both
patients rank every domain in an earlier block above every domain in a later
block.

For example, suppose both patients rank bulbar function first and fine motor
function last, but rank gross motor and respiratory function in opposite orders.
Their blocks are
\[
\{\text{Bulbar}\}\succ
\{\text{Gross motor},\text{Respiratory}\}\succ
\{\text{Fine motor}\}.
\]
If one patient instead places fine motor function second and the other still
places it last, all three remaining domains may enter the second block.

Within each block, PROOF uses the \emph{dominance rule} in
equation~\eqref{eq:dom}. A patient wins if at least one domain favors that
patient and none favors the other. If the domains favor opposing patients or all
are tied, the pair proceeds to the next block.

If neither patient has won after the final priority block,
PROOF compares the patients' ALSFRS-R total scores, each calculated
as the sum of the four domain scores. The patient with the higher
total wins, and equal totals yield a tie. At this stage, a one-point
advantage in one domain offsets a one-point disadvantage in another.
That tradeoff follows from the choice to sum the scores. Applying
a similar tiebreaker in another setting requires a clinical
justification for the tradeoffs implied by the outcome scales. Our framework
represents PROOF's total-score tiebreaker as an
optional terminal block containing all endpoints
(Section~\ref{sec:3.3propagation}).

\section{Co-Priority Win Statistics}
\label{sec:proposed_methods}

For each treated--control pair, we begin with one unit of comparison
contribution and proceed through its priority blocks in order. Within each
block, the assigned rule evaluates the co-priority endpoints jointly.
Propagation combines these evaluations across blocks. Because a rule can divide
the contribution reaching its block, a single pair may ultimately contribute to
wins, losses, and ties.

We first specify the blocks and the information available to their evaluation
rules, then derive the final pairwise contributions and their population
summaries. We use $(i,j)$ when distinguishing pairs and suppress these indices
when working with a fixed pair.

\subsection{Block Formation and Comparison Profiles}
\label{sec:3.1blocks}

Suppose the same endpoint priorities apply to every treated--control pair.
Let $\mathcal G=(\mathcal G_1,\ldots,\mathcal G_B)$ denote the trial-wide
partition defined in Section~\ref{sec:blockwise_endpoints}, with $\mathcal G_1$
evaluated first. For each pair, we record whether each endpoint in a block
favors treatment, favors control, or yields a tie under its comparison rule.

For $\mathcal G_b=\{b_1,\ldots,b_{m_b}\}$, define the
\emph{within-block comparison profile}
\[
\begin{aligned}
\boldsymbol\phi_{\mathcal G_b}(i,j)
&\coloneqq
\boldsymbol\phi_{\mathcal G_b}(\mathbf Y_i^T,\mathbf Y_j^C)\\
&=
\bigl(
\phi_{b_1}(Y_{ib_1}^T,Y_{jb_1}^C),
\ldots,
\phi_{b_{m_b}}(Y_{ib_{m_b}}^T,Y_{jb_{m_b}}^C)
\bigr)
\in\{-1,0,+1\}^{m_b},
\qquad b=1,\ldots,B.
\end{aligned}
\]
Each entry indicates whether the corresponding endpoint
favors treatment $(+1)$, favors control $(-1)$, or yields
a tied comparison $(0)$. The ordering
of entries is only for notation and does not impose a
priority ordering within the block.

\subsection{Within-Block Evaluation Rules}
\label{sec:3.2rules}

For $b=1,\ldots,B$, a \emph{within-block evaluation rule} is a measurable
function of the patients' block-specific outcomes,

\begin{equation}\label{eq:within_block_rule}
\begin{gathered}
\psi_{\mathcal G_b}(\mathbf Y^T_{\mathcal G_b},
                   \mathbf Y^C_{\mathcal G_b})
\coloneqq
(q_{Win,b},q_{Loss,b},q_{Remain,b})\in[0,1]^3,\\
q_{Win,b}+q_{Loss,b}+q_{Remain,b}=1.
\end{gathered}
\end{equation}
The outputs are \emph{allocation proportions}. Of the contribution
entering block $b$, $q_{Win,b}$ is the proportion assigned to wins,
$q_{Loss,b}$ is the proportion assigned to losses, and $q_{Remain,b}$
is the proportion remaining after the block is evaluated.
If $R_b$ enters block $b$, the remaining portion is
$R_{b+1}=R_bq_{Remain,b}$ (Section~\ref{sec:3.3propagation}).

Equation~\eqref{eq:within_block_rule} allows rules to use
the original outcomes, as in PROOF's
total-score tiebreaker described in Section~\ref{sec:proof}.
We focus on \emph{profile-based evaluation rules}, which
depend on outcomes only through the within-block comparison
profile $\boldsymbol\phi_{\mathcal G_b}$. For these rules,
we write $\psi_{\mathcal G_b}(\boldsymbol\phi_{\mathcal G_b})$
as shorthand. Because each endpoint is first assessed using
its own comparison criteria, profile-based rules combine
comparisons across different units, scales, and outcome types
without adding the original values. They generally cannot
recover a total-score comparison, however, because the profile
does not retain the magnitudes of outcome differences.
Such a comparison requires the original outcomes and a
clinically meaningful scoring convention.

Regardless of whether a rule uses profiles or original
outcomes, it must satisfy \emph{patient-reversal symmetry}:
exchanging the patients interchanges the win and loss
allocation proportions while leaving the remaining
proportion unchanged. For block-specific outcome vectors
$u$ and $v$, this requires
\begin{equation}\label{eq:reversal_symmetry}
\psi_{\mathcal G_b}(v,u)
=
\bigl(q_{Loss,b}(u,v),q_{Win,b}(u,v),q_{Remain,b}(u,v)\bigr).
\end{equation}
For profile-based rules, endpoint comparisons are assumed
to reverse sign when the patients are exchanged. Evaluating
$-\boldsymbol\phi_{\mathcal G_b}$ must therefore interchange
the win and loss proportions obtained from
$\boldsymbol\phi_{\mathcal G_b}$ while preserving the
remaining proportion.

With the same blocks and rule assignments for every pair, reversal symmetry
in each block ensures that exchanging the patients interchanges their final
win and loss contributions and preserves their tie contribution.

Whereas patient-reversal symmetry is required of every rule,
\emph{co-importance} is an optional property of within-block
evaluation. It means that no endpoint is favored solely
because of its identity, in contrast to co-priority, which
is established by block formation. For profile-based rules,
we express co-importance through \emph{endpoint permutation
invariance}: permuting the entries of the comparison profile
leaves the allocation proportions unchanged. This property applies after endpoint-specific comparison
criteria have been applied and does not require identical
units, scales, or clinical thresholds. Co-priority endpoints may instead
receive unequal importance within their block.
Appendix~\ref{app:general-weighting} discusses this
extension, and Appendix~\ref{app:weighted-rules} presents
weighted extensions that permit unequal within-block importance
while retaining patient-reversal symmetry.

In this paper, we consider six co-important, profile-based rules:
all (ALL), dominance (DOM), relative majority (RMAJ),
simple majority (SMAJ), co-important fractional (COIF),
and rotation (ROT). Each treats endpoint identities symmetrically,
but they differ in how favorable, unfavorable, and tied
comparisons determine the allocation proportions.
For a fixed block size, endpoint permutation invariance
allows these rules to be expressed using only the counts
\[
\begin{aligned}
n_{Win,b}
&\coloneqq
\sum_{k\in\mathcal G_b}\mathbf{1}\{\phi_k=+1\},\\
n_{Loss,b}
&\coloneqq
\sum_{k\in\mathcal G_b}\mathbf{1}\{\phi_k=-1\},\\
n_{Tie,b}
&\coloneqq m_b-n_{Win,b}-n_{Loss,b}.
\end{aligned}
\]
Thus $n_{Win,b}+n_{Loss,b}+n_{Tie,b}=m_b$, where $n_{Tie,b}$ counts tied endpoint comparisons within the block. Below, $\psi_b$ abbreviates
$\psi_{\mathcal G_b}$ with its profile argument suppressed.

We organize the six rules into two classes according to
how they allocate contributions. A \emph{whole-contribution
rule} returns one of $(1,0,0)$, $(0,1,0)$, or $(0,0,1)$,
so the entire incoming contribution is assigned to wins, assigned to
losses, or retained for the next step. A
\emph{fractional-contribution rule} can divide that
contribution among multiple categories. When every block
uses a whole-contribution rule, the final pairwise
contributions are mutually exclusive win, loss, and tie
indicators. When fractional-contribution rules are used,
a pair may contribute to multiple categories, although
this need not occur for every pair.

\subsubsection{Whole-Contribution Profile-Based Rules}

\begin{enumerate}

\item \emph{All (ALL).}
Every endpoint must favor the same patient for the
block to be resolved:
\begin{equation}\label{eq:all_rule}
\psi_b^{\mathrm{all}}
\coloneqq
\begin{cases}
(1,0,0), & n_{Win,b}=m_b,\\
(0,1,0), & n_{Loss,b}=m_b,\\
(0,0,1), & \text{otherwise}.
\end{cases}
\end{equation}
Each endpoint has veto power. ALL thus defines a composite comparison for a pair of patients.

\item \emph{Dominance (DOM).}
At least one endpoint must favor a patient, and none
may favor the other:
\begin{equation}\label{eq:dom}
\psi_b^{\mathrm{dominance}}
\coloneqq
\begin{cases}
(1,0,0), & n_{Win,b}>0,\ n_{Loss,b}=0,\\
(0,1,0), & n_{Loss,b}>0,\ n_{Win,b}=0,\\
(0,0,1), & \text{otherwise}.
\end{cases}
\end{equation}
DOM permits tied endpoints and is the within-block rule used in PROOF.

\item \emph{Relative majority (RMAJ).}
The block favors whichever patient has more favorable
endpoint comparisons:
\begin{equation}\label{eq:relative_majority_rule}
\psi_b^{\mathrm{rel-maj}}
\coloneqq
\begin{cases}
(1,0,0), & n_{Win,b}>n_{Loss,b},\\
(0,1,0), & n_{Loss,b}>n_{Win,b},\\
(0,0,1), & n_{Win,b}=n_{Loss,b}.
\end{cases}
\end{equation}
Decisive comparisons receive equal votes. Tied endpoints cast no vote.

\item \emph{Simple majority (SMAJ).}
More than half of all endpoints in the block must
favor the same patient:
\begin{equation}\label{eq:simple_majority_rule}
\psi_b^{\mathrm{simp-maj}}
\coloneqq
\begin{cases}
(1,0,0), & n_{Win,b}>m_b/2,\\
(0,1,0), & n_{Loss,b}>m_b/2,\\
(0,0,1), & \text{otherwise}.
\end{cases}
\end{equation}
Tied comparisons remain in the denominator.

\end{enumerate}

\subsubsection{Fractional-Contribution Profile-Based Rules}

Fractional rules can divide a contribution among categories. The two considered
here allocate it proportionally, using different reference sets.

\begin{enumerate}
\setcounter{enumi}{4}

\item \emph{Co-important fractional (COIF).}
Each endpoint receives an equal share of the incoming
contribution, allocated according to its comparison:
\begin{equation}\label{eq:equal_share_rule}
\psi_b^{\mathrm{COIF}}
\coloneqq
\left(
\frac{n_{Win,b}}{m_b},
\frac{n_{Loss,b}}{m_b},
\frac{n_{Tie,b}}{m_b}
\right).
\end{equation}

\item \emph{Rotation (ROT).}
Only decisive endpoint comparisons receive equal
shares of the incoming contribution:
\begin{equation}\label{eq:rotation_rule}
\psi_b^{\mathrm{rot}}
\coloneqq
\begin{cases}
\displaystyle
\left(
\frac{n_{Win,b}}{d_b},
\frac{n_{Loss,b}}{d_b},
0
\right), & d_b>0,\\[6pt]
(0,0,1), & d_b=0,
\end{cases}
\end{equation}
where $d_b\coloneqq n_{Win,b}+n_{Loss,b}$ counts decisive comparisons.

Under a uniformly selected ordering within a block, each decisive endpoint is
equally likely to be the first decisive endpoint \citep{mou2025integrating}.
Treatment and control therefore prevail in fractions $n_{Win,b}/d_b$ and
$n_{Loss,b}/d_b$ of orderings when $d_b>0$. When $d_b=0$, every ordering
proceeds to the next block. Applying $\psi_b^{\mathrm{rot}}$ block by block
reproduces the rotation average for each pair. With shared blocks and no
terminal block, the resulting win ratio is RWR. Conditional on
preference-reconciled blocks, the same argument averages over each pair's own
admissible orderings.

\end{enumerate}

\subsubsection{Interpreting Our Six Co-Important Rules}

Table~\ref{tab:rule-classes} groups the rules by the criterion for allocating
contributions and the set of endpoint comparisons to which it applies. The
reference set matters whenever a block contains both decisive and tied
comparisons (Appendix~\ref{app:reference-sets}).

\begin{table}[H]
\centering
\caption{Classification of the six within-block evaluation
rules by evaluation criterion and reference set.}
\label{tab:rule-classes}
\begin{tabular}{lcc}
\hline
\textbf{Evaluation criterion}
& \textbf{All endpoints}
& \textbf{Decisive comparisons}\\
\hline
Unanimity               & ALL  & DOM\\
Majority                & SMAJ & RMAJ\\
Proportional allocation & COIF & ROT\\
\hline
\end{tabular}
\end{table}

The unanimity rules give an opposing comparison veto power. The majority rules
allow favorable comparisons to outweigh opposing ones, with thresholds other
than one-half available in Appendix~\ref{app:huiman_maj}. Both fractional rules
retain the shares favoring each patient. COIF also preserves the shares of tied
endpoints for the next block. ROT reallocates those shares among
the decisive endpoints. The two agree when every endpoint is decisive or when
none is.

Two four-endpoint profiles illustrate the difference. The entries below are the
allocation proportions $(q_{Win,b},q_{Loss,b},q_{Remain,b})$.
\[
\begin{array}{l|cc}
\text{Rule} & (+1,0,0,0) & (+1,+1,-1,0)\\
\hline
\text{ALL}  & (0,0,1) & (0,0,1)\\
\text{DOM}  & (1,0,0) & (0,0,1)\\
\text{SMAJ} & (0,0,1) & (0,0,1)\\
\text{RMAJ} & (1,0,0) & (1,0,0)\\
\text{COIF} & (1/4,0,3/4) & (1/2,1/4,1/4)\\
\text{ROT}  & (1,0,0) & (2/3,1/3,0)
\end{array}
\]

In the first profile, the only decisive endpoint favors treatment. Whether the
other three endpoints count toward the criterion determines whether the block
assigns a full win, passes the full contribution onward, or passes three-quarters onward. In the
second, two favorable comparisons outnumber the one unfavorable comparison but
represent only half of the four endpoints. This separates RMAJ from SMAJ. Only
the fractional rules retain contributions favoring both patients.

\subsection{Propagation Across Blocks and Final Pairwise Contributions}
\label{sec:3.3propagation}

For the trial-wide sequence $\mathcal G$, write $\Gamma$ for the fixed block
construction and $\psi$ for the prespecified assignment of evaluation rules.
Rules may depend on block position and composition. For a fixed pair,
let $R_b$ be the portion of the original comparison entering
block $b$, with $R_1\coloneqq 1$. The block assigns $R_bq_{Win,b}$ to wins and
$R_bq_{Loss,b}$ to losses. Only the remainder passes to the next block,
\begin{equation}\label{eq:credit_reach}
R_{b+1}
\coloneqq R_bq_{Remain,b},
\qquad
R_b
=\prod_{v<b}q_{Remain,v},
\end{equation}
where the empty product for $b=1$ equals one.
Appendices~\ref{app:appendix_prop} and~\ref{app:propagation} give worked examples.

Summing the win and loss contributions across blocks
gives, for $c\in\{Win,Loss\}$,
\begin{equation}\label{eq:pair_win_loss_credit}
Q_{c,ij}^{\psi,\Gamma}
\coloneqq
\sum_{b=1}^{B} R_bq_{c,b}.
\end{equation}
The portion remaining after the final
block becomes the tie contribution:
\begin{equation}\label{eq:pair_tie_credit}
Q_{Tie,ij}^{\psi,\Gamma}
\coloneqq R_{B+1}
=\prod_{b=1}^{B}q_{Remain,b}.
\end{equation}

Equations~\eqref{eq:credit_reach}--\eqref{eq:pair_tie_credit}
define the
final pairwise random contribution vector
\[
\mathbf Q_{ij}^{\psi,\Gamma}
=
\bigl(
Q_{Win,ij}^{\psi,\Gamma},
Q_{Loss,ij}^{\psi,\Gamma},
Q_{Tie,ij}^{\psi,\Gamma}
\bigr)^\top.
\]
The patients' records determine this vector once $\Gamma$ and $\psi$ are specified.

Because the within-block allocation proportions sum
to one, propagation preserves the total contribution
at every block:
\[
R_b
=
R_bq_{Win,b}
+
R_bq_{Loss,b}
+
R_{b+1}.
\]
Summing across blocks gives
\begin{equation}
Q_{Win,ij}^{\psi,\Gamma}
+
Q_{Loss,ij}^{\psi,\Gamma}
+
Q_{Tie,ij}^{\psi,\Gamma}
=1.
\end{equation}
All three final contributions are nonnegative and
therefore lie in $[0,1]$. Hence,
$\mathbf Q_{ij}^{\psi,\Gamma}$ takes values in
the probability simplex
\[
\Delta_3
\coloneqq
\left\{
\mathbf x\in[0,1]^3:
\sum_{c=1}^3 x_c=1
\right\}.
\]
Lower-priority blocks evaluate only the remaining portion. Win and loss
contributions assigned at higher priorities are retained.

When every block uses a whole-contribution rule, the
original contribution remains intact until assigned
to a win or loss, or becomes a tie after the final
block. Consequently, $R_b\in\{0,1\}$ and
$\mathbf Q_{ij}^{\psi,\Gamma}$ takes values in
$\{(1,0,0)^\top,(0,1,0)^\top,(0,0,1)^\top\}$.
Fractional-contribution rules instead allow the
random vector to take other values in $\Delta_3$,
representing contributions to multiple categories.

\paragraph{Pair-specific blocks and a final tiebreaker.}
When patients report endpoint rankings, the prespecified procedure $\Gamma$
can reconcile the rankings separately for each pair, as in PROOF
(Section~\ref{sec:proof}). Let $\mathbf O_i^T$ and $\mathbf O_j^C$ denote
the two patient records, including their rankings when used. Write
$\overline{\mathcal G}_{ij}=\Gamma(\mathbf O_i^T,\mathbf O_j^C)$ for the
complete ordered sequence evaluated for this pair. Its first $B_{ij}$ blocks
partition the endpoints. Both their composition and their number may vary
across pairs. We use PROOF reconciliation in all pair-specific analyses.
Exchanging the patients must preserve the block sequence and
rule assignments for patient-reversal symmetry to hold.

A prespecified tiebreaker, such as PROOF's comparison of total scores, enters
the sequence as one additional block. It may revisit all $M$ endpoints and
receives only the contribution remaining after the priority blocks. In
equations~\eqref{eq:pair_win_loss_credit} and~\eqref{eq:pair_tie_credit},
replace $B$ by the length of the complete sequence, $\bar B_{ij}=B_{ij}+1$
with a tiebreaker and $\bar B_{ij}=B_{ij}$ otherwise. The same recursion then
applies to every pair. A trial-wide sequence is the special case in which
$\Gamma$ returns the same blocks for all pairs.

\subsection{Estimands and Estimation}
\label{sec:esti}

Fix $\Gamma$, $\psi$, and a follow-up horizon $S$. Evaluate the final pairwise
contribution vector $\mathbf Q_{ij}^{\psi,\Gamma}$ using the information
available through $S$.

The population quantities of interest are the
expected win, loss, and tie contributions for an
independently selected treated--control pair.
Let $\mathbf O^A$ denote an arm-$A$ patient's
observed record through $S$, with
$\mathbf O^A=\mathbf Y^A$ when no preferences are
needed and $\mathbf O^A=(\mathbf Y^A,\mathbf P^A)$
when block construction uses the patient's reported
ranking $\mathbf P^A$. For censored endpoints,
$\mathbf Y^A$ includes the observed follow-up times
and censoring indicators used in the comparisons.

Let $\mathbf O^T\sim F_T$ and
$\mathbf O^C\sim F_C$ denote independent records
drawn from the treatment and control populations,
respectively. The prespecified comparison method
defines a measurable pairwise kernel
\[
h_S^{\psi,\Gamma}(\mathbf o^T,\mathbf o^C)
=
\bigl(
h_{Win,S}^{\psi,\Gamma}(\mathbf o^T,\mathbf o^C),
h_{Loss,S}^{\psi,\Gamma}(\mathbf o^T,\mathbf o^C),
h_{Tie,S}^{\psi,\Gamma}(\mathbf o^T,\mathbf o^C)
\bigr)^\top,
\]
whose components are nonnegative and sum to one.
Applying this kernel to the independently drawn
records gives the random pairwise contribution vector
\[
\mathbf Q^{\psi,\Gamma}(S)
\coloneqq
h_S^{\psi,\Gamma}(\mathbf O^T,\mathbf O^C).
\]
For an observed treated--control pair, the corresponding
contributions are
\[
\mathbf Q_{ij}^{\psi,\Gamma}
=
h_S^{\psi,\Gamma}(\mathbf O_i^T,\mathbf O_j^C).
\]

Following the two-sample formulation of
\citet{bebu2016large}, we define the population
quantities as expected pairwise contributions,
extending the usual win and loss indicators to
allow fractional contributions. Specifically,
the population mean contribution vector is
\begin{equation}\label{eq:contribution_estimand}
\begin{aligned}
\theta^{\psi,\Gamma}(S)
&\coloneqq
\bigl(
p_{Win}^{\psi,\Gamma}(S),
p_{Loss}^{\psi,\Gamma}(S),
p_{Tie}^{\psi,\Gamma}(S)
\bigr)^\top\\
&=
\mathbb E\left[
\mathbf Q^{\psi,\Gamma}(S)
\right]\\
&=
\mathbb E\left[
h_S^{\psi,\Gamma}(\mathbf O^T,\mathbf O^C)
\right].
\end{aligned}
\end{equation}
Thus, $p_c^{\psi,\Gamma}(S)$ is the expected
contribution to category
$c\in\{Win,Loss,Tie\}$ from a randomly selected
treated--control pair. The corresponding estimator
averages the contributions over all $N_TN_C$
observed pairs:
\begin{equation}\label{eq:contribution_estimator}
\widehat\theta^{\psi,\Gamma}(S)
=
\frac{1}{N_TN_C}
\sum_{i=1}^{N_T}\sum_{j=1}^{N_C}
\mathbf Q_{ij}^{\psi,\Gamma}.
\end{equation}
Its components
$\widehat p_c^{\psi,\Gamma}(S)$ estimate the
respective expected contributions. Although the
pairwise comparisons are not independent because
patients appear in multiple pairs, these estimators
are two-sample U-statistics.

When every block, including any terminal block,
uses a whole-contribution rule, the components
of $\mathbf Q^{\psi,\Gamma}(S)$ are mutually
exclusive indicators. In this case,
\[
p_c^{\psi,\Gamma}(S)
=
\Pr\bigl(Q_c^{\psi,\Gamma}(S)=1\bigr)
\]
is the probability of category $c$, estimated by the observed proportion
$\widehat p_c^{\psi,\Gamma}(S)$. With fractional rules, $p_c^{\psi,\Gamma}(S)$
measures the expected portion assigned to $c$. It can differ from the
probability that the portion is positive.
Appendix~\ref{app:probabilistic-interpretations} gives a probability
interpretation through an auxiliary randomized comparison. Estimation itself
requires no randomization.

Using these expected contributions, we define the
co-priority win ratio (CPWR), net benefit (CPNB),
win odds (CPWO), and desirability of outcome ranking
(CPDOOR) as
\begin{equation}\label{eq:copriority_summaries}
\begin{aligned}
\operatorname{CPWR}(\psi,\Gamma;S)
&\coloneqq
\frac{p_{Win}^{\psi,\Gamma}(S)}
     {p_{Loss}^{\psi,\Gamma}(S)},\\
\operatorname{CPNB}(\psi,\Gamma;S)
&\coloneqq
p_{Win}^{\psi,\Gamma}(S)
-p_{Loss}^{\psi,\Gamma}(S),\\
\operatorname{CPWO}(\psi,\Gamma;S)
&\coloneqq
\frac{
p_{Win}^{\psi,\Gamma}(S)
+\frac12p_{Tie}^{\psi,\Gamma}(S)
}{
p_{Loss}^{\psi,\Gamma}(S)
+\frac12p_{Tie}^{\psi,\Gamma}(S)
},\\
\operatorname{CPDOOR}(\psi,\Gamma;S)
&\coloneqq
p_{Win}^{\psi,\Gamma}(S)
+\frac12p_{Tie}^{\psi,\Gamma}(S),
\end{aligned}
\end{equation}
where ratios require positive denominators.

Their plug-in estimators replace
$p_c^{\psi,\Gamma}(S)$ with
$\widehat p_c^{\psi,\Gamma}(S)$.
In particular, CPWR compares the two expected contributions by taking their ratio after averaging over pairs.

For notational simplicity, suppressing the
arguments $(\psi,\Gamma;S)$ in the following
identities, the expected contributions sum to one,
so
\[
\operatorname{CPNB}
=2\operatorname{CPDOOR}-1,
\qquad
\operatorname{CPWO}
=
\frac{\operatorname{CPDOOR}}
     {1-\operatorname{CPDOOR}}.
\]
Thus, CPNB, CPWO, and CPDOOR express the same
contrast between expected win and loss contributions
on different scales. CPWR additionally depends on
the total expected resolved contribution,
$p_{Win}+p_{Loss}=1-p_{Tie}$, through
\[
\operatorname{CPWR}
=
\frac{1-p_{Tie}+\operatorname{CPNB}}
     {1-p_{Tie}-\operatorname{CPNB}}.
\]

All these estimands depend on the prespecified
comparison method and the arm-specific distributions
$F_T$ and $F_C$. Under trial-wide block construction,
$\Gamma$ produces the same priority structure for
every pair. Under preference-reconciled construction,
the expectation also averages over the pair-specific
priority structures induced by the patients' rankings.
Thus, the population estimands depend on the
block-construction procedure rather than any single
realized block sequence.

Censoring or a missing assessment can leave the comparison profile
for a priority block incomplete. In the death--hospitalization
hierarchy of Pocock et al., an inconclusive survival comparison
passes the entire pairwise comparison to hospitalization. With
co-priority endpoints, the portion passed to the next block also
depends on the other comparisons in the block and the within-block
rule. Suppose block $b$ contains two endpoints, one favors treatment,
and the other cannot be evaluated. Under COIF, the observed endpoint
assigns $R_b/2$ to a win, but the allocation of the other $R_b/2$
is undetermined. If the comparison procedure codes the inconclusive
endpoint as a tie, the resulting profile is $(+1,0)$. For this
profile, COIF passes $R_b/2$ to the next block, ALL passes the
entire $R_b$, and DOM assigns the entire $R_b$ to a win.

Thus, the prespecified handling of incomplete comparisons enters
the co-priority win statistics through each pair's final win, loss,
and tie contributions. The unadjusted CPWR, for example, estimates
the ratio of the expected win and loss contributions obtained from
the observed records. Even under independent censoring, shorter
follow-up can leave an otherwise decisive comparison inconclusive,
changing both the contribution assigned at that block and the
portion available to lower-priority blocks. 

\subsection{Large-Sample Inference}
\label{sec:inference}

Inference is based on the final pairwise kernel
$h_S^{\psi,\Gamma}$, which incorporates block formation,
within-block evaluation, and propagation. Consequently,
the same approach applies to trial-wide or
preference-reconciled blocks and to whole or fractional
contributions. For fixed $\psi$, $\Gamma$, and $S$,
the estimator in Equation~\eqref{eq:contribution_estimator}
is a two-sample U-statistic. Since every kernel component
lies in $[0,1]$, finite second moments hold automatically.

We suppress dependence on $\psi$, $\Gamma$, and $S$
throughout this subsection. Because
$Q_{Tie,ij}=1-Q_{Win,ij}-Q_{Loss,ij}$,
it suffices to work with the win--loss subvectors
\[
\widetilde h_{ij}
\coloneqq
(Q_{Win,ij},Q_{Loss,ij})^\top,
\qquad
\vartheta
\coloneqq(p_{Win},p_{Loss})^\top,
\qquad
\widehat\vartheta
\coloneqq(\widehat p_{Win},\widehat p_{Loss})^\top.
\]
These are the first two components of the pairwise
kernel, its expectation, and its estimator,
respectively. All four treatment summaries are
functions of $\vartheta$, so no separate covariance
calculation for ties is needed.

Assume independent, identically distributed observations
within each arm, independent arms, and
$N_T/N\to\rho\in(0,1)$ as $N=N_T+N_C\to\infty$.
Following the multivariate two-sample U-statistic
argument of \citet{bebu2016large},
\[
\sqrt N(\widehat\vartheta-\vartheta)
\xrightarrow{d}
N_2(0,\Sigma),
\]
where
\[
\Sigma
=
\frac{1}{\rho}
\operatorname{Var}\left\{
\mathbb E[\widetilde h(\mathbf O^T,\mathbf O^C)
\mid\mathbf O^T]
\right\}
+
\frac{1}{1-\rho}
\operatorname{Var}\left\{
\mathbb E[\widetilde h(\mathbf O^T,\mathbf O^C)
\mid\mathbf O^C]
\right\}.
\]
Here, $\widetilde h$ denotes the first two components
of the population pairwise kernel. Ordinary Wald
inference for a particular treatment summary
additionally requires differentiability of that
summary at $\vartheta$ and a positive first-order
asymptotic variance.

To estimate the covariance of $\widehat\vartheta$,
average each participant's contributions over the
opposing arm:
\[
\overline h_{T,i}
\coloneqq
\frac{1}{N_C}\sum_{j=1}^{N_C}\widetilde h_{ij},
\qquad
\overline h_{C,j}
\coloneqq
\frac{1}{N_T}\sum_{i=1}^{N_T}\widetilde h_{ij}.
\]
Let $S_T$ and $S_C$ be the sample covariance
matrices of
$\{\overline h_{T,i}\}_{i=1}^{N_T}$ and
$\{\overline h_{C,j}\}_{j=1}^{N_C}$,
computed with denominators $N_T-1$ and $N_C-1$,
respectively. The first-order covariance estimator is
\begin{equation}\label{eq:projection_covariance_estimator}
\widehat V
\coloneqq
\frac{S_T}{N_T}+\frac{S_C}{N_C}
=
\begin{pmatrix}
\widehat V_{11} & \widehat V_{12}\\
\widehat V_{12} & \widehat V_{22}
\end{pmatrix}.
\end{equation}
The diagonal entries estimate the variances of
$\widehat p_{Win}$ and $\widehat p_{Loss}$,
and the off-diagonal entry estimates their covariance.
This calculation accounts for dependence among
comparisons sharing a participant.

Standard errors for the treatment summaries follow
from the multivariate delta method. In particular,
the estimated variance of
$\log\widehat{\operatorname{CPWR}}$ is
\[
s^2
=
\frac{\widehat V_{11}}{\widehat p_{Win}^{\,2}}
+
\frac{\widehat V_{22}}{\widehat p_{Loss}^{\,2}}
-
\frac{2\widehat V_{12}}
     {\widehat p_{Win}\widehat p_{Loss}}.
\]
For positive population win and loss contributions
and positive first-order asymptotic variance of the
log-win ratio, an asymptotic $(1-\alpha)$ confidence
interval for CPWR and a Wald test of
$H_0:\operatorname{CPWR}=1$ are
\begin{equation}\label{eq:cpwr_wald_inference}
\begin{gathered}
CI_{1-\alpha}
=
\exp\left\{
\log\widehat{\operatorname{CPWR}}
\pm z_{1-\alpha/2}s
\right\},\\
Z
=
\frac{\log\widehat{\operatorname{CPWR}}}{s},
\qquad
p=2\Phi(-|Z|).
\end{gathered}
\end{equation}
These calculations require positive estimated win
and loss contributions and a finite, positive
estimated standard error.

Inference for CPNB, CPWO, and CPDOOR follows by
applying the same delta method to their respective
functions of $\vartheta$, subject to the corresponding
domain and positive-variance conditions.
Alternatively, confidence intervals for CPDOOR
and CPWO can be obtained by monotonically
transforming a confidence interval for CPNB
using the identities in Section~\ref{sec:esti},
provided its endpoints lie within the domains
of those transformations.

\section{Simulation Studies}\label{sec:simulation_studies}
The two simulation studies below evaluate finite-sample inference and how
disagreement within priority blocks affects the contribution of lower-priority
outcomes. All methods within a configuration use the same simulated trials.

\subsection{Simulation 1: Large-Sample Inference}
\label{sec:sim1}

This study examines the finite-sample performance of the proposed
log-CPWR standard errors, confidence intervals, and tests across
sample sizes and block designs. We consider both shared blocks and
pair-specific blocks constructed from patients' preferences. Binary
outcomes and a finite set of patient rankings allow us to calculate
each population CPWR exactly and assess bias and coverage against
its exact target (Appendix~\ref{app:sim1-exact-cpwr}).

Each participant has six independent binary outcomes, with $1$
denoting a favorable outcome. Under the global null, every outcome
has success probability $0.40$ in both arms. Under the alternative,
control probabilities remain $0.40$, while treatment probabilities
are
\[
\mathbf p_T=(0.40,0.50,0.50,0.50,0.50,0.50).
\]
Treatment therefore benefits endpoints 2--6 but has no effect on
endpoint 1. These outcome distributions are the same across all
seven block designs, which fall into three settings.

\begin{enumerate}
    \item \textbf{Shared blocks (one design).}
    Every treated--control pair uses
    \[
    \mathcal G_1=\{1\},\qquad
    \mathcal G_2=\{2,3,4\},\qquad
    \mathcal G_3=\{5,6\}.
    \]
    Pairs tied on endpoint 1 proceed to the second block, and any
    remaining portion passes to the third. Treatment
    benefit enters only through these two lower-priority blocks.

    \item \textbf{Shared-top preferences (three designs).}
    Every patient ranks endpoint 1 first, but rankings of endpoints
    2--6 may differ. Patients draw from a set of $K\in\{3,5,10\}$
    rankings. For each treated--control pair, the procedure in
    Section~\ref{sec:proof} reconciles the two rankings into
    ordered blocks. The first block is always $\{1\}$, and the
    subsequent blocks depend on the two rankings.

    \item \textbf{Unrestricted preferences (three designs).}
    Patients again draw from a set of $K\in\{3,5,10\}$ rankings,
    but may disagree about the highest-priority endpoint.
    Endpoints benefiting from treatment can therefore enter
    the first block.
\end{enumerate}

For each preference setting, the first $K$ rows of
Table~\ref{tab:sim1-rankings} define the available rankings, so
the ranking sets are nested. Each participant independently draws
one ranking with probability $1/K$, independently of their outcomes,
and retains it across all pairwise comparisons. Both treatment arms
use the same ranking distribution, and the available rankings remain
fixed across simulation replicates.

\begin{table}[!htbp]
\centering\small
\caption{Patient rankings in Simulation 1, listed from highest
to lowest priority. The first $K$ rows define the available
rankings for $K\in\{3,5,10\}$ in each preference setting.
The symbol $\succ$ denotes higher priority.}
\label{tab:sim1-rankings}
\begin{tabular}{rll}
\toprule
Row & Shared top & Unrestricted \\
\midrule
1  & $1\succ2\succ3\succ4\succ5\succ6$ & $1\succ2\succ3\succ4\succ5\succ6$ \\
2  & $1\succ3\succ2\succ4\succ5\succ6$ & $2\succ1\succ3\succ4\succ5\succ6$ \\
3  & $1\succ4\succ2\succ3\succ5\succ6$ & $1\succ3\succ2\succ4\succ5\succ6$ \\
4  & $1\succ2\succ3\succ5\succ4\succ6$ & $3\succ2\succ1\succ4\succ5\succ6$ \\
5  & $1\succ3\succ2\succ4\succ6\succ5$ & $2\succ3\succ4\succ1\succ5\succ6$ \\
6  & $1\succ5\succ2\succ3\succ4\succ6$ & $4\succ1\succ3\succ2\succ5\succ6$ \\
7  & $1\succ6\succ3\succ2\succ5\succ4$ & $5\succ2\succ1\succ3\succ6\succ4$ \\
8  & $1\succ4\succ5\succ2\succ6\succ3$ & $6\succ3\succ2\succ5\succ1\succ4$ \\
9  & $1\succ5\succ3\succ6\succ2\succ4$ & $4\succ5\succ6\succ2\succ3\succ1$ \\
10 & $1\succ6\succ5\succ4\succ3\succ2$ & $6\succ5\succ4\succ3\succ2\succ1$ \\
\bottomrule
\end{tabular}
\end{table}

For the selected ranking sets, increasing $K$ from 3 to 10 reduces
the expected number of reconciled blocks from $4.89$ to $2.98$
under shared-top preferences and from $5.11$ to $2.40$ under
unrestricted preferences. In the unrestricted $K=10$ design,
$52\%$ of ranking pairs yield a single six-endpoint block. These
averages over the $K^2$ equally likely ranking pairs depend on
which rankings the set contains. Increasing $K$ alone need not
increase disagreement (Appendix~\ref{app:sim1-block-structure}).

Crossing the seven designs with the six within-block evaluation
rules yields 42 configurations. For each outcome scenario, block
design, and total sample size
$N\in\{50,200,1000,2500,5000,10000\}$, we generate 10,000
independent trials with equal arm sizes. Within each trial, all
six rules use the same outcomes and, where applicable, the same
patient rankings. We apply each rule throughout the hierarchy
without a terminal tiebreaker. On the log-CPWR scale, we assess
bias, the ratio of the mean estimated standard error to the
empirical standard deviation (SE/SD), and coverage of nominal
$95\%$ Wald intervals. We also estimate the rejection probability
of the two-sided level-$0.05$ Wald test of
$H_0:\operatorname{CPWR}=1$, which gives type I error under the
global null and power under the alternative.

\begin{figure}[H]
\centering
\includegraphics[width=\linewidth,
  height=0.5\textheight]{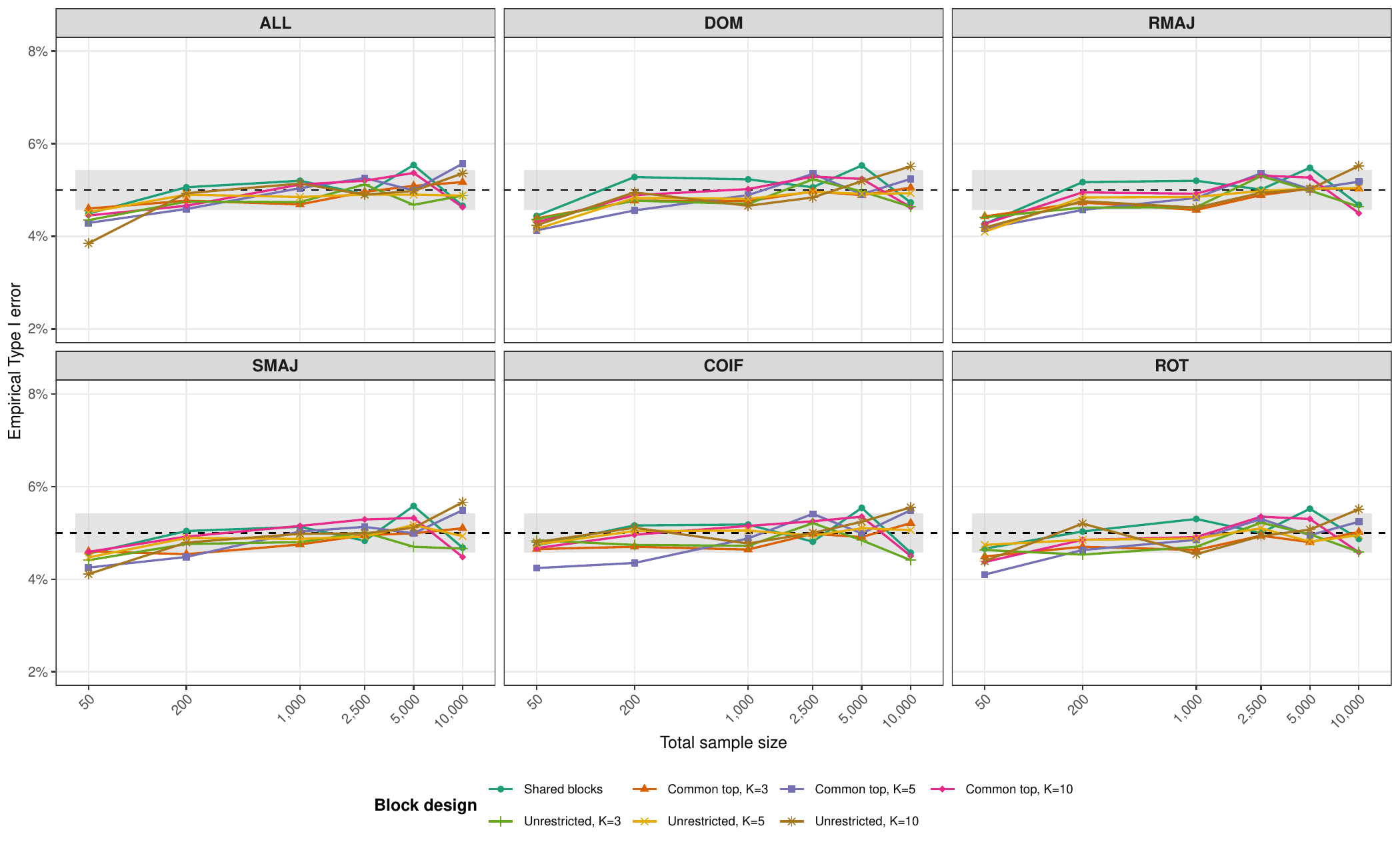}
\caption{Empirical type I error under the global null in
Simulation 1.\\ {\footnotesize Each panel represents one
within-block evaluation rule, with curves for the shared-block
design and the six preference-reconciled designs. The dashed
line marks the nominal $5\%$ level. The shaded band gives the
approximate pointwise $95\%$ Monte Carlo reference range
($4.57\%$--$5.43\%$) based on 10,000 trials.}}
\label{fig:sim1-null-type1}
\end{figure}

Under the global null, the population CPWR equals one for all
42 configurations. Empirical type I error tended to fall below
$5\%$ at $N=50$ and ranged from $4.35\%$ to $5.66\%$ for
$N\geq200$ (Figure~\ref{fig:sim1-null-type1}).

Under the alternative, the population CPWR depends on both the
within-block rule and the block design
(Table~\ref{tab:sim1-targets}). With shared blocks, for example,
the same endpoint-specific treatment effects yield population
CPWRs ranging from $1.13$ for ALL to $1.30$ for RMAJ.

\begin{table}[!htbp]
\centering\small
\setlength{\tabcolsep}{3pt}
\caption{Population CPWRs under the alternative in Simulation 1,
calculated exactly and rounded to two decimal places. Under the
global null, all population CPWRs equal one.}
\label{tab:sim1-targets}
\begin{tabular}{@{}lrrrrrr@{}}
\toprule
Block design & ALL & DOM & RMAJ & SMAJ & COIF & ROT \\
\midrule
Shared blocks
& 1.13 & 1.29 & 1.30 & 1.25 & 1.20 & 1.23 \\
\addlinespace
Shared top, $K=3$
& 1.23 & 1.26 & 1.26 & 1.25 & 1.22 & 1.23 \\
Shared top, $K=5$
& 1.21 & 1.26 & 1.26 & 1.24 & 1.22 & 1.23 \\
Shared top, $K=10$
& 1.12 & 1.26 & 1.30 & 1.22 & 1.18 & 1.23 \\
\addlinespace
Unrestricted, $K=3$
& 1.36 & 1.33 & 1.33 & 1.37 & 1.30 & 1.28 \\
Unrestricted, $K=5$
& 1.45 & 1.44 & 1.43 & 1.47 & 1.37 & 1.34 \\
Unrestricted, $K=10$
& 1.46 & 1.64 & 1.63 & 1.61 & 1.40 & 1.39 \\
\bottomrule
\end{tabular}
\end{table}

All trials yielded valid log-CPWR inference. Across designs,
rules, sample sizes, and outcome scenarios, absolute bias never
exceeded $4.20\%$ of the empirical SD, and SE/SD ranged from
$0.98$ to $1.04$. At $N=50$, confidence intervals tended to be
slightly conservative. For $N\geq200$, coverage ranged from
$94.34\%$ to $95.65\%$. Changing the ranking sets did not
consistently worsen calibration. Appendix~\ref{app:sim1-complete-results}
(Tables~\ref{tab:sim1-all}--\ref{tab:sim1-rotation}) reports
results for each rule and block design.
Appendices~\ref{app:sim1-monte-carlo} and~\ref{app:sim1-calibration} provide further diagnostics.

Table~\ref{tab:sim1-inference-preview} illustrates the inference
results for the shared-block design at $N=1000$. All six rules
had type I error close to $5\%$ under the null and coverage close
to $95\%$ under the alternative, yet their power varied
substantially. ALL requires superiority on every endpoint in a
block to declare a win. For many pairs, ALL assigned neither a win
nor a loss in the two blocks where treatment was beneficial,
and power was only $20.54\%$. DOM and RMAJ detected the specified
benefit in more than $91\%$ of trials.

\begin{table}[!htbp]
\centering\small
\setlength{\tabcolsep}{4pt}
\caption{Inference for the six within-block rules in the
shared-block design of Simulation 1 at $N=1000$ (500 per arm),
based on 10,000 trials per scenario. Bias is on the log-CPWR
scale and multiplied by $10^3$. SE/SD is the ratio of the mean
estimated standard error to the empirical standard deviation.
Coverage is the percentage of nominal $95\%$ Wald intervals
containing the rule-specific target.}
\label{tab:sim1-inference-preview}
\begin{tabular}{@{}lrrrrrr@{}}
\toprule
& \multicolumn{1}{c}{Null}
& \multicolumn{5}{c}{Alternative} \\
\cmidrule(lr){2-2}\cmidrule(l){3-7}
Rule & \shortstack{Type I\\error (\%)}
     & \shortstack{True\\CPWR}
     & \shortstack{Bias\\$\times 10^3$}
     & SE/SD & \shortstack{Coverage\\(\%)}
     & \shortstack{Power\\(\%)} \\
\midrule
ALL  & 5.20 & 1.13 & 1.93 & 0.99 & 94.77 & 20.54 \\
DOM  & 5.23 & 1.29 & 1.48 & 0.99 & 94.70 & 91.35 \\
RMAJ & 5.20 & 1.30 & 1.41 & 0.99 & 94.77 & 91.56 \\
SMAJ & 5.13 & 1.25 & 1.74 & 0.99 & 94.70 & 62.74 \\
COIF & 5.18 & 1.20 & 1.33 & 0.99 & 94.87 & 65.70 \\
ROT  & 5.30 & 1.23 & 1.30 & 1.00 & 94.74 & 81.78 \\
\bottomrule
\end{tabular}
\end{table}

With pair-specific blocks, the effect of changing the ranking set
also depended on the rule. Under shared-top preferences, increasing
$K$ from 3 to 10 reduced the population CPWR for ALL from $1.23$
to $1.12$ and its power at $N=1000$ from $78.15\%$ to $20.59\%$.
For RMAJ, the same change increased the population CPWR from $1.26$
to $1.30$ and power from $87.75\%$ to $91.68\%$. Thus, even with
endpoint 1 ranked first by every patient, the larger blocks formed
from these ranking sets had different consequences for detecting
benefit on the lower-priority endpoints. Under unrestricted
preferences, endpoints benefiting from treatment could enter the
first block, and every rule achieved at least $93.82\%$ power at
$N=1000$ across the three ranking sets.

Each rule and block design defines its own population contrast.
Differences in power therefore reflect both the criterion used to
define treatment benefit and the sampling variability of the
corresponding estimator (Appendices~\ref{app:sim1-exact-cpwr}
and~\ref{app:sim1-power-results}).

\subsection{Simulation 2: Interpreting the Within-Block Rules}
\label{sec:simulation2}

We next examine how the six within-block rules summarize opposing
treatment effects in two settings. In the first, treatment improves
two endpoints and harms a third of equal priority. In the second,
treatment improves all three higher-priority endpoints but harms a
lower-priority endpoint. The first scenario illustrates how each rule
evaluates disagreement within a block. The second illustrates how that
evaluation determines the contribution of a subsequent block.

In both scenarios, the $M$ outcomes for participant $i$ follow
\[
\mathbf Y_i\mid Z_i=z
\sim \mathcal N_M(z\boldsymbol\tau,\Sigma_M),
\qquad z\in\{0,1\},
\]
where $Z_i=1$ denotes treatment and $Z_i=0$ denotes control.
Participants are independent, and $\Sigma_M$ has unit marginal
variances and exchangeable correlation $0.3$. Larger values are
favorable for every endpoint. For each treated--control pair,
endpoint $k$ favors treatment if $Y_k^T-Y_k^C>0.5$, favors control
if $Y_k^T-Y_k^C<-0.5$, and favors neither patient otherwise. Within
each scenario, we draw 2,000,000 independent treated--control
difference vectors from $\mathcal N_M(\boldsymbol\tau,2\Sigma_M)$
and apply all six rules to the same endpoint comparisons. We
approximate the population CPWR by the ratio of the mean win and
loss contributions and the population CPNB by their difference.

\paragraph{Scenario 1: Conflicting effects within one block.}
Three endpoints form a single co-priority block,
$\mathcal G_1=\{1,2,3\}$, with mean differences
$\boldsymbol\tau=(0.4,0.4,-0.8)$. The two favorable mean
differences sum to the magnitude of the unfavorable mean difference.
For a pair with comparison profile $(+1,+1,-1)$, ALL and DOM leave
the pair tied, RMAJ and SMAJ assign a win, and COIF and ROT each
assign two-thirds to a win and one-third to a loss. Each rule's
population summary averages its contributions over all such profiles.

\paragraph{Scenario 2: Opposing effects across priority blocks.}
The three endpoints in $\mathcal G_1=\{1,2,3\}$ now each have a
favorable mean difference of $0.4$. A fourth endpoint, in the
lower-priority block $\mathcal G_2=\{4\}$, has an unfavorable mean
difference of $-0.8$. Each rule retains the win and loss contributions
assigned in block~1 and passes only the remaining portion to
block~2. All six rules evaluate endpoint~4 in the same way once
that portion reaches it.

\begin{table}[!htbp]
\centering\small
\setlength{\tabcolsep}{4pt}
\caption{Population CPWR and CPNB for both scenarios in Simulation~2.
In Scenario~1, three co-priority endpoints have mean differences
$(0.4,0.4,-0.8)$. In Scenario~2, the three endpoints in block~1
each have mean difference $0.4$, and the endpoint in block~2 has
mean difference $-0.8$.}
\label{tab:sim2-illustration}
\begin{tabular}{@{}lrrrrrrr@{}}
\toprule
& \multicolumn{2}{c}{Scenario 1: One block}
& \multicolumn{5}{c}{Scenario 2: Two ordered blocks} \\
\cmidrule(lr){2-3}\cmidrule(l){4-8}
& \multicolumn{2}{c}{Final}
& & \multicolumn{2}{c}{Net benefit contribution}
& \multicolumn{2}{c}{Final} \\
\cmidrule(lr){2-3}\cmidrule(lr){5-6}\cmidrule(l){7-8}
Rule & CPWR & CPNB
& \shortstack{Passed to\\block 2 (\%)}
& Block 1 & Block 2 & CPWR & CPNB \\
\midrule
ALL  & 0.978 & $-0.002$ & 77.6 & $+0.124$ & $-0.361$ & 0.551 & $-0.237$ \\
DOM  & 0.978 & $-0.006$ & 34.9 & $+0.249$ & $-0.175$ & 1.174 & $+0.074$ \\
RMAJ & 1.043 & $+0.017$ & 16.9 & $+0.284$ & $-0.088$ & 1.510 & $+0.196$ \\
SMAJ & 1.068 & $+0.022$ & 32.8 & $+0.256$ & $-0.168$ & 1.209 & $+0.088$ \\
COIF & 1.012 & $+0.005$ & 26.6 & $+0.210$ & $-0.126$ & 1.196 & $+0.084$ \\
ROT  & 1.003 & $+0.002$ &  2.2 & $+0.261$ & $-0.012$ & 1.667 & $+0.249$ \\
\bottomrule
\end{tabular}
\par\smallskip
\begin{minipage}{0.97\linewidth}\footnotesize
Entries are Monte Carlo approximations based on 2,000,000 independent
reference pairs per scenario. In Scenario~2, ``Passed to block~2''
is the mean percentage of the original pairwise comparison passed
from block~1 to block~2. The two block-specific net benefit
contributions sum to the final CPNB before rounding.
\end{minipage}
\end{table}

When effects conflict within a single block, the population summaries
are close to neutral, but their direction depends on the rule
(Table~\ref{tab:sim2-illustration}). ALL and DOM slightly favor
control, both with a CPWR of $0.978$. The two majority rules favor
treatment, with CPWRs of $1.043$ for RMAJ and $1.068$ for SMAJ.
The fractional rules give smaller positive net benefits:
$0.005$ for COIF and $0.002$ for ROT. Thus, even when the marginal
mean differences sum to zero, the rules need not balance wins and
losses across treated--control pairs.

When effects oppose one another across blocks, the first block
contributes positively to net benefit under every rule. The
lower-priority endpoint favors control, but its contribution varies
substantially with the rule used in the first block. Considered on its own, the first block gives ALL the largest
CPWR (approximately $3.48$) and the smallest CPNB ($0.124$) among the
six rules. Unanimous wins are more frequent than unanimous losses, but
together they account for only $22.4\%$ of pairs. ALL passes an
average of $77.6\%$ of each comparison to block~2, where the
contribution of $-0.361$ outweighs the first block's $+0.124$.
ALL is consequently the only rule whose final summary favors
control (CPWR $0.551$, CPNB $-0.237$). ROT passes only $2.2\%$
to block~2, so the lower-priority endpoint reduces net benefit
by just $0.012$, leaving a final CPNB of $0.249$ and a CPWR of
$1.667$. Across the two scenarios, the within-block rule therefore
determines both how conflicting endpoint comparisons contribute to
the population summary and how much of each pair's comparison is
available to lower-priority endpoints.
Appendix~\ref{app:sim2-details} gives the expected win, loss, and
tie contributions and the Monte Carlo standard errors for the
population approximations.

\section{Data Examples}\label{sec:data_examples}

We reexamine BestAIR and a trial of ursodeoxycholic acid (UDCA) using trial-wide
blocks. Both analyses are exploratory because the original trials did not
prespecify these hierarchies, comparison margins, or win-statistic estimands.
Within each trial, the six rules and the strict-hierarchy benchmarks use
identical participants and endpoint comparisons. ROT yields the rotation win
ratio (RWR).

We report estimates, 95\% confidence intervals, and two-sided Wald tests on the
log-win-ratio scale using the two-sample U-statistic projection covariance
estimator. The analyses are unadjusted for baseline covariates, use no outcome
imputation, and involve no multiplicity adjustment. Each test concerns its
rule-specific estimand, not the difference between rules. Further data-processing
details appear in Appendix~\ref{app:data-preparation}.

\subsection{BestAIR: Blood Pressure and Sleep Outcomes}
\label{sec:bestair}

The BestAIR trial randomized 169 patients with
moderate-to-severe obstructive sleep apnea (OSA) and
established cardiovascular disease (CVD) or multiple
CVD risk factors to conservative medical therapy,
sham CPAP, active continuous positive airway pressure
(CPAP), or active CPAP with motivational enhancement
\citep{zhang2018national,gleason2014challenges}.
Published intention-to-treat analyses pooled the active
and control arms and found a modest, nonsignificant
difference in 24-hour systolic blood pressure (SBP;
$-2.70$ mmHg, 95\% CI $-5.90$ to $0.60$; $p=0.105$),
alongside a reduction in daytime sleepiness measured
by the Epworth Sleepiness Scale (ESS; $-1.0$ point,
$p=0.040$) \citep{zhao2017effect}.

Our exploratory secondary analysis uses baseline and
six-month measurements from version 0.6.1 of the
National Sleep Research Resource dataset
\citep{nsrrBestAIR}. We retain the active-versus-control
pooling. Complete baseline and six-month measurements on all four outcomes
were available for 60 of 83 CPAP participants (72.3\%) and 51 of 86 controls
(59.3\%), providing $60\times51=3{,}060$ treated--control pairs.
Table~\ref{tab:bestair_characteristics} summarizes these outcomes in the
complete-case sample.

\begin{table}[H]
\caption{\label{tab:bestair_characteristics}
BestAIR: baseline, six-month, and change scores in the complete-case sample.}
\centering
\footnotesize
\setlength{\tabcolsep}{5pt}
\renewcommand{\arraystretch}{1.05}
\begin{adjustbox}{max width=\linewidth}
\begin{tabular}{@{}lccc@{}}
\toprule
Outcome
& Overall ($N=111$)
& CPAP ($N=60$)
& Control ($N=51$) \\
\midrule

\multicolumn{4}{@{}l}{
\textit{24-hour systolic blood pressure (mmHg)}} \\
\quad Baseline
& 123.4 (11.2) & 121.7 (9.9) & 125.5 (12.3) \\
\quad Six months
& 125.3 (12.5) & 122.9 (10.6) & 128.1 (14.0) \\
\quad Improvement
& -1.9 (9.2) & -1.2 (8.7) & -2.6 (9.9) \\

\addlinespace
\multicolumn{4}{@{}l}{\textit{Epworth Sleepiness Scale}} \\
\quad Baseline
& 8.0 (4.4) & 8.1 (4.0) & 8.0 (4.9) \\
\quad Six months
& 6.7 (4.0) & 6.2 (3.4) & 7.4 (4.5) \\
\quad Improvement
& 1.3 (3.7) & 1.9 (3.4) & 0.5 (3.9) \\

\addlinespace
\multicolumn{4}{@{}l}{
\textit{PROMIS Sleep Disturbance}} \\
\quad Baseline
& 22.0 (6.9) & 22.2 (7.4) & 21.7 (6.2) \\
\quad Six months
& 17.6 (6.7) & 16.8 (6.7) & 18.5 (6.6) \\
\quad Improvement
& 4.4 (6.1) & 5.4 (6.4) & 3.2 (5.4) \\

\addlinespace
\multicolumn{4}{@{}l}{
\textit{PROMIS Sleep-Related Impairment}} \\
\quad Baseline
& 17.6 (6.7) & 17.9 (6.8) & 17.4 (6.5) \\
\quad Six months
& 14.5 (5.8) & 13.9 (5.6) & 15.2 (6.1) \\
\quad Improvement
& 3.2 (4.7) & 4.0 (4.9) & 2.1 (4.4) \\
\bottomrule
\end{tabular}
\end{adjustbox}
\par\smallskip
\begin{minipage}{0.98\linewidth}
\scriptsize
Values are means (SD). Improvement is the baseline value minus the six-month value.
CPAP = continuous positive airway pressure. PROMIS = Patient-Reported Outcomes Measurement Information System.
\end{minipage}
\end{table}

We consider a comparison hierarchy with 24-hour SBP
improvement as the highest-priority endpoint and
three co-priority sleep outcomes:
\begin{equation*}
\begin{aligned}
\mathcal G_1
&\coloneqq \{\text{24-hour SBP improvement}\},\\
\mathcal G_2
&\coloneqq \{\text{ESS improvement},\\
&\qquad \text{Sleep Disturbance improvement},\\
&\qquad \text{Sleep-Related Impairment improvement}\}.
\end{aligned}
\end{equation*}
The sleep outcomes are ESS and the PROMIS Sleep
Disturbance and Sleep-Related Impairment measures
\citep{johns1991epworth,buysse2010sleep}.
The PROMIS measures differ from the SF-36 domains
considered in the published quality-of-life analysis.
For each endpoint, improvement is defined as baseline
minus six-month score, so larger values are favorable.
The SBP comparison is decisive only when the difference
in improvement between a treated and control participant
exceeds $5$ mmHg in absolute value; otherwise, the
comparison proceeds to the sleep block. Sleep improvements
are compared with zero margins, so a sleep-endpoint comparison is tied only
when the two improvements are equal.

The six strict hierarchies retain SBP first and permute the sleep endpoints.
Table~\ref{tab:bestair} compares their win ratios with the six blockwise
summaries.

\begin{table}[H]
\caption{\label{tab:bestair}
BestAIR: comparison of co-priority win statistics.}
\centering
\setlength{\tabcolsep}{4pt}
\begin{adjustbox}{max width=\linewidth}
\begin{tabular}{@{}lcccc@{}}
\toprule
Method &
CPWR (95\% CI) &
CPNB (95\% CI) &
CPWO (95\% CI) &
$p$-value \\
\midrule
RWR (ROT) &
1.25 [0.81, 1.91] &
0.11 [-0.10, 0.32] &
1.25 [0.81, 1.91] & 0.31 \\
All (ALL) &
1.28 [0.77, 2.12] &
0.10 [-0.11, 0.31] &
1.22 [0.80, 1.86] & 0.35 \\
Dominance (DOM) &
1.29 [0.79, 2.09] &
0.11 [-0.10, 0.32] &
1.24 [0.81, 1.90] & 0.32 \\
Relative majority (RMAJ) &
1.26 [0.81, 1.95] &
0.11 [-0.10, 0.33] &
1.25 [0.81, 1.93] & 0.31 \\
Simple majority (SMAJ) &
1.26 [0.81, 1.96] &
0.11 [-0.10, 0.33] &
1.26 [0.82, 1.94] & 0.30 \\
Co-important fractional (COIF) &
1.25 [0.81, 1.92] &
0.11 [-0.10, 0.32] &
1.24 [0.81, 1.90] & 0.32 \\
\bottomrule
\end{tabular}
\end{adjustbox}
\par\smallskip
\begin{minipage}{0.98\linewidth}
\scriptsize

All comparisons use improvement from baseline
to six months, with priority blocks
$\mathcal G_1=\{\text{SBP}\}$ and
$\mathcal G_2=\{\text{ESS},\text{SD},\text{SRI}\}$.
The SBP comparison uses a $5$ mmHg margin,
whereas sleep comparisons use zero margins.
RWR averages the win and loss contributions separately across the six
strict hierarchies that rank SBP first, then takes their ratio.
Confidence intervals are 95\% Wald intervals,
and $p$-values test CPWR $=1$.
\end{minipage}
\end{table}

All six methods favored CPAP in point estimates,
with CPWRs ranging from 1.25 (COIF and RWR) to
1.29 (DOM), and CPNBs ranging from 0.10 (ALL)
to approximately 0.11 for the remaining methods.
The six strict-hierarchy win ratios ranged from
1.23 to 1.28. Nevertheless, every 95\% CPWR
confidence interval included one, and every 95\%
CPNB confidence interval included zero. Thus,
the exploratory analysis did not provide strong
evidence of an overall treatment advantage under
any of these comparison procedures.

Of 3,060 pairs, SBP determined 1,201 wins and 1,005 losses. Only 854 pairs
(27.90\%) reached the sleep block. ALL resolved 322 and DOM resolved 449,
including 127 additional pairs with at least one decisive comparison and no
opposition. SMAJ resolved 798 and RMAJ resolved 807. Among the nine pairs with
one decisive comparison and two ties, one favored CPAP and eight favored
control, accounting for RMAJ's slightly smaller CPWR before rounding. The final
tie contribution was about 0.02 for both majority rules, 0.13 for DOM, and 0.17
for ALL.

COIF and RWR gave the same CPWR to two decimal
places (1.25), but their underlying allocations
differed. They can allocate contributions
differently only when a sleep block contains both
decisive and tied endpoint comparisons. Such
profiles occurred in 174 of the 854 pairs reaching
the sleep block (20.4\%), or 5.7\% of all
pairs. Relative to COIF, rotation increased total
win and loss contributions by nearly the same
proportions (2.01\% and 2.06\%), leaving their
ratio almost unchanged. No pair reaching the
sleep block had all three comparisons tied, so
rotation left no final tie contribution; COIF
retained a tie contribution of 0.02.

These findings illustrate that a similar CPWR
need not imply similar pairwise allocations.
The published mixed-model results and the present
win statistics also address different estimands,
follow-up periods, outcome sets, and analysis
populations. In particular, the published
treatment effects for 24-hour SBP and ESS cannot
be combined directly to predict an overall win
ratio: the SBP margin determines which pairs
reach the lower-priority sleep outcomes, and the
within-block rule determines how those comparisons
are combined.

\subsection{UDCA: Multiple Manifestations of Progression}
\label{sec:udca}

We next consider the randomized, double-blind trial of
ursodeoxycholic acid (UDCA) versus placebo in 180 patients
with primary biliary cirrhosis (PBC), a chronic cholestatic
liver disease \citep{lindor1994ursodeoxycholic}.
The original primary endpoint was time to first treatment
failure, a composite including death, liver transplantation,
clinical or histological progression, bilirubin doubling,
worsening fatigue or pruritus, drug toxicity, and voluntary
withdrawal. The original analysis found delayed treatment
failure with UDCA ($p<0.01$), although death or
transplantation did not differ significantly between
groups ($p=0.18$). These findings motivate an analysis
that explicitly prioritizes more serious clinical outcomes.

Our exploratory secondary analysis uses the
\texttt{udca2} dataset from the R package
\texttt{survival}, which records eight clinical,
histological, biochemical, and symptomatic endpoints
separately. All 170 participants in the dataset
were included (86 UDCA, 84 placebo), providing
$86\times84=7{,}224$ treated--control pairs.
Table~\ref{tab:udca_characteristics} summarizes observed events by priority block.

\begin{table}[H]
\caption{\label{tab:udca_characteristics}
UDCA: observed events by priority block.}
\centering
\footnotesize
\setlength{\tabcolsep}{5pt}
\renewcommand{\arraystretch}{1.05}
\begin{adjustbox}{max width=\linewidth}
\begin{tabular}{@{}lccc@{}}
\toprule
Endpoint, n (\%)
& Overall ($N=170$)
& UDCA ($N=86$)
& Placebo ($N=84$) \\
\midrule

\multicolumn{4}{@{}l}{\textit{Block 1}} \\
Death
& 16 (9.4) & 6 (7.0) & 10 (11.9) \\
\addlinespace
\multicolumn{4}{@{}l}{\textit{Block 2}} \\
Liver transplantation
& 12 (7.1) & 6 (7.0) & 6 (7.1) \\
\addlinespace
\multicolumn{4}{@{}l}{\textit{Block 3}} \\
Esophageal varices
& 25 (14.7) & 8 (9.3) & 17 (20.2) \\
Ascites
& 6 (3.5) & 1 (1.2) & 5 (6.0) \\
Encephalopathy
& 4 (2.4) & 3 (3.5) & 1 (1.2) \\
\addlinespace
\multicolumn{4}{@{}l}{\textit{Block 4}} \\
Histologic progression
& 20 (11.8) & 8 (9.3) & 12 (14.3) \\
Doubling of bilirubin
& 17 (10.0) & 2 (2.3) & 15 (17.9) \\
\addlinespace
\multicolumn{4}{@{}l}{\textit{Block 5}} \\
Worsening of symptoms
& 16 (9.4) & 7 (8.1) & 9 (10.7) \\
\bottomrule
\end{tabular}
\end{adjustbox}
\par\smallskip
\begin{minipage}{0.98\linewidth}
\footnotesize
\textit{Note.}
Median time from study entry to the last on-study visit was 3.7 years
[IQR 3.0, 4.5] with UDCA and 3.0 years [IQR 2.1, 4.2] with placebo. Event frequencies
represent observed events during follow-up and
are not adjusted for censoring or differences
in follow-up duration. Participants may experience
multiple endpoint events. Symptom worsening denotes
worsening by two recorded stages, and varices
denotes their development rather than variceal
bleeding.
UDCA = ursodeoxycholic acid;
IQR = interquartile range.
\end{minipage}
\end{table}

Rather than analyzing the first treatment-failure
event, we compare patients through five ordered
priority blocks:
\begin{align*}
\mathcal G_1
&\coloneqq \{\text{Death}\},\\
\mathcal G_2
&\coloneqq \{\text{Liver transplantation}\},\\
\mathcal G_3
&\coloneqq \{\text{Varices, ascites, encephalopathy}\},\\
\mathcal G_4
&\coloneqq \{\text{Histologic progression, bilirubin doubling}\},\\
\mathcal G_5
&\coloneqq \{\text{Symptom worsening}\}.
\end{align*}
Death and transplantation take precedence over
clinical complications, progression measures, and
symptoms. This hierarchy is illustrative and was
not prespecified in the original trial. Drug toxicity
and voluntary withdrawal are not included as endpoints.
Later event times are favorable, and bilirubin
doubling is defined relative to baseline. Censored
observations are retained. When observed follow-up cannot establish which
patient had the later event time, the endpoint comparison receives a score of zero.

The $3!\times2!=12$ strict hierarchies permute endpoints within $\mathcal G_3$
and $\mathcal G_4$ and preserve block order. Table~\ref{tab:udca} compares them
with the six blockwise rules.

\begin{table}[H]
\caption{\label{tab:udca}
UDCA: comparison of co-priority win statistics.}
\centering
\scriptsize
\setlength{\tabcolsep}{3pt}
\resizebox{\textwidth}{!}{%
\begin{tabular}{@{}lccccc@{}}
\toprule
Method
& CPWR (95\% CI)
& CPNB (95\% CI)
& CPWO (95\% CI)
& CPDOOR (95\% CI)
& $p$-value \\
\midrule
RWR (ROT)
& 2.36 [1.43, 3.87]
& 0.24 [0.11, 0.38]
& 1.64 [1.23, 2.18]
& 0.62 [0.55, 0.69]
& $<0.001$ \\

All (ALL)
& 1.45 [0.76, 2.75]
& 0.06 [-0.05, 0.17]
& 1.14 [0.91, 1.42]
& 0.53 [0.48, 0.59]
& 0.26 \\

Dominance (DOM)
& 2.35 [1.42, 3.86]
& 0.24 [0.11, 0.37]
& 1.63 [1.23, 2.17]
& 0.62 [0.55, 0.69]
& $<0.001$ \\

Relative majority (RMAJ)
& 2.35 [1.42, 3.86]
& 0.24 [0.11, 0.37]
& 1.63 [1.23, 2.17]
& 0.62 [0.55, 0.69]
& $<0.001$ \\

Simple majority (SMAJ)
& 1.45 [0.76, 2.74]
& 0.06 [-0.05, 0.17]
& 1.14 [0.91, 1.42]
& 0.53 [0.48, 0.59]
& 0.26 \\

Co-important fractional (COIF)
& 1.95 [1.16, 3.28]
& 0.15 [0.04, 0.26]
& 1.36 [1.08, 1.71]
& 0.58 [0.52, 0.63]
& 0.011 \\
\bottomrule
\end{tabular}%
}
\par\smallskip
\begin{minipage}{0.98\linewidth}
\scriptsize
\textit{Note.}
The priority blocks are
$\mathcal G_1=\{D\}$,
$\mathcal G_2=\{TX\}$,
$\mathcal G_3=\{V,A,E\}$,
$\mathcal G_4=\{H,B\}$, and
$\mathcal G_5=\{S\}$,
where D = death; TX = transplantation;
V = varices; A = ascites; E = encephalopathy;
H = histologic progression;
B = bilirubin doubling; and S = symptom worsening.
RWR averages the 12 strict hierarchies preserving
the order of these blocks. Confidence intervals
are 95\% Wald intervals based on U-statistic
inference and the delta method. Reported
$p$-values test CPWR $=1$ on the log-CPWR scale.
\end{minipage}
\end{table}

All estimated win ratios exceeded one, favoring
UDCA, but the results differed substantially
according to the within-block evaluation rule.
DOM and RMAJ gave identical estimates, with
CPWR 2.35 (95\% CI 1.42--3.86), CPNB 0.24,
and an expected tie contribution of 0.40.
These results were close to RWR, with CPWR
2.36 (95\% CI 1.43--3.87), and to the 12
strict-hierarchy win ratios, which ranged
from 2.30 to 2.42; all corresponding confidence
intervals excluded one. In contrast, ALL and
SMAJ each gave CPWR approximately 1.45
($p=0.26$), with confidence intervals including
one. Both left approximately 0.65 of the
expected comparison contribution tied and
gave CPNB approximately 0.06.

Of the 5,557 pairs reaching the complications block $\mathcal G_3$, DOM and
RMAJ each assigned 1,102 wins and 394 losses, whereas ALL resolved no pairs. The rules would differ on a two-to-one split among three decisive
comparisons, but no such profile occurred. In the two-endpoint block $\mathcal
G_4$, DOM and RMAJ agree for every profile. These two observations explain their
identical final estimates.

SMAJ resolved only three pairs at $\mathcal G_3$, all as losses.
At $\mathcal G_4$, both ALL and SMAJ require two comparisons favoring the same
patient. The small difference between their estimates therefore arose entirely
from the three pairs at $\mathcal G_3$. Both events in $\mathcal G_4$ were
observed less often with UDCA than with placebo. Bilirubin doubled in 2/86
versus 15/84 participants, and histologic progression occurred in 8/86 versus
12/84. These marginal counts describe events over the available follow-up.
The blockwise comparisons also depend on event timing and on which pairs
reach the block.

COIF gave intermediate estimated win, loss, and tie contributions of
$(0.31,0.16,0.53)$ and a CPWR of 1.95 (95\% CI 1.16--3.28, $p=0.011$). Its win
ratio compares expected contributions because a pair can contribute to both wins
and losses. Table~\ref{tab:udca} gives the corresponding CPNB, CPWO, and CPDOOR
estimates and intervals.

The original time-to-first-failure analysis
and these hierarchical summaries address
different questions, use different analysis
populations, and need not agree in magnitude
or statistical significance. In particular,
a favorable hierarchical win ratio does not
establish a treatment effect on death or
transplantation alone. When higher-priority
blocks pass a portion of the comparison onward, lower-priority
outcomes can influence the final summary,
with their contribution depending on the
within-block rule and observed follow-up.
The differences among these estimates
illustrate the consequences of how
co-priority endpoints are evaluated,
rather than differences in efficiency
for a common estimand.

\section{Discussion}\label{sec:discussion}

When endpoints share clinical priority, specifying which endpoints belong
in a block leaves an important question open. What makes one patient's
outcomes preferable when some domains favor treatment and others favor
control or yield a tie? If superiority on every domain is required, ALL
gives each endpoint veto power. If each domain should contribute an equal
share of the comparison, COIF assigns that share according to the
endpoint result and carries the shares of tied endpoints forward. Under
ROT, each decisive endpoint receives an equal share, and the comparison
continues only if all endpoints in the block are tied. These rules treat
endpoint identities symmetrically while expressing different clinical
judgments about the same comparison profile. Prespecified weights can
also express unequal importance among endpoints that share priority.

The same choices arise when priority blocks are constructed from patient
preferences. In PROOF, two endpoints can share priority for a pair even
when neither patient ranked them equally. Preference reconciliation
determines which domains are compared together, dominance determines
whether their comparisons favor either patient, and the ALSFRS-R total
score provides a final tiebreaker. The reconciled blocks can therefore
support other within-block rules when the clinical question calls for a
different way of combining domain comparisons. Under a whole-contribution
rule at every block, the CPWR compares the probabilities of a treatment
win and a treatment loss. With fractional contributions, it compares
the corresponding expected contributions.

In Simulation~1, coverage of nominal 95\% confidence intervals ranged
from 94.34\% to 95.65\% for $N\geq200$ across the settings examined.
Simulation~2 illustrates why the choice of estimand matters even when
inference is well calibrated. In the two-block scenario, treatment
improved all three higher-priority outcomes on average but worsened the
lower-priority outcome. ALL passed 77.6\% of the original comparison
onward on average, enough for the lower-priority outcome to reverse the
direction of net benefit. ROT passed only 2.2\% onward. The resulting
population CPWRs were 0.55 under ALL and 1.67 under ROT, even though
both procedures used the same endpoint comparisons and block order.

In BestAIR, the 5~mmHg systolic blood pressure margin determined which
pairs reached the sleep outcomes. COIF and ROT could differ only for
the 174 of 3,060 pairs whose sleep comparisons included both tied and
decisive endpoints. Rotation increased win and loss contributions in
nearly the same proportion, so both CPWR estimates rounded to 1.25.
In UDCA, the within-block rule had a larger effect. Among the 5,557
pairs reaching the complications block, ALL resolved none, whereas DOM
assigned 1,102 wins and 394 losses. The final CPWR estimates were 1.45
under ALL and 2.35 under DOM. Reporting which pairs reached a block and
how much of their comparison continued helps explain why two rules can
give similar ratios in one trial and substantially different ratios in
another.

Both applications used unadjusted comparisons and post hoc hierarchies.
In BestAIR, complete measurements were available for 72.3\% of the CPAP
group and 59.3\% of controls, so the reported CPWR compares participants
with complete measurements in each arm. In UDCA, observed follow-up
determined which event times could be ordered and hence how much of the
comparison reached lower-priority outcomes. A CPWR defined for complete
outcomes through a common horizon would require assumptions that identify
the corresponding expected win and loss contributions. Covariate-adjusted
estimation and methods for incomplete assessments and censored event
times are directions for further work.

For a trial using co-priority win statistics, investigators should
prespecify the priority blocks, endpoint comparison criteria,
within-block rules, handling of incomplete comparisons, including missing and censored outcomes, and any final
tiebreaker. Examining alternative clinically justified rules can show
which conclusions depend on these choices. A related approach defines
the target as the least favorable population net benefit over a
prespecified collection of hierarchies or thresholds
\citep{li2026worstcase}. This takes the minimum after averaging over
pairs. Extending inference to a collection of blockwise procedures
would allow investigators to assess whether a conclusion holds across
several clinically defensible definitions of a favorable comparison.

\section*{Acknowledgements}
K.H. was supported by the National Heart, Lung,
and Blood Institute of the National Institutes of Health
under award T32HL079896. The Best Apnea Interventions in Research (BestAIR) was supported by the National Heart, Lung, and Blood Institute (1U34HL105277) and a grant from ResMed Foundation. Equipment was donated by ResMed and Philips Respironics. The National Sleep Research Resource which hosted the BESTAIR data was supported by the National Heart, Lung, and Blood Institute (R24 HL114473, 75N92019R002). 
\bibliography{references}

\bibliographystyle{SageH}

\clearpage
\def\ARXIVAPPENDIX{}
\onecolumn
\appendix
\setcounter{table}{0}
\setcounter{figure}{0}
\renewcommand{\thetable}{A\arabic{table}}
\renewcommand{\thefigure}{A\arabic{figure}}
\renewcommand{\theHtable}{A.\arabic{table}}
\renewcommand{\theHfigure}{A.\arabic{figure}}

\huge{Supplementary Material}

\normalsize

\section{Simulation 1: Design Details and Results}
\label{app:sim1-results}

For the designs in Section~\ref{sec:sim1}, we calculate the population targets
exactly and use repeated trials to assess inference for each target.

\subsection{Expected Number of Reconciled Blocks}
\label{app:sim1-block-structure}

For each preference design in Section~\ref{sec:sim1},
patients independently select one of the $K$ rankings
in Table~\ref{tab:sim1-rankings}, each with probability
$1/K$. Thus, all $K^2$ ordered treated--control ranking
pairs are equally likely. The expected number of
reconciled blocks is obtained by applying the procedure
in Section~\ref{sec:proof} to every ranking pair and
averaging the resulting block counts.

For example, the shared-top design with $K=3$ uses
\[
\begin{aligned}
r_1&=(1,2,3,4,5,6),\\
r_2&=(1,3,2,4,5,6),\\
r_3&=(1,4,2,3,5,6).
\end{aligned}
\]
Reconciling $r_1$ with $r_2$ gives five blocks,
while reconciling either with $r_3$ gives four.
Identical rankings produce six singleton blocks.
The block counts across all nine ordered pairs are
\[
\begin{pmatrix}
6 & 5 & 4\\
5 & 6 & 4\\
4 & 4 & 6
\end{pmatrix},
\]
giving an expected number of blocks of
\[
\frac{44}{9}\approx4.89.
\]

Applying the same calculation to each preference
design gives
\[
\begin{array}{lccc}
\hline
& K=3 & K=5 & K=10\\
\hline
\text{Shared top}
& 4.89 & 4.40 & 2.98\\
\text{Unrestricted}
& 5.11 & 4.40 & 2.40\\
\hline
\end{array}
\]

Identical rankings yield six singleton blocks. At the other extreme, 52 of the
100 ranking pairs in the unrestricted $K=10$ design yield one six-endpoint
block. The expected block counts depend only on the selected rankings.
Increasing $K$ alone need not produce fewer blocks.

\subsection{Exact Population Win Ratios for Simulation 1}
\label{app:sim1-exact-cpwr}

For Simulation 1, population win ratios can be calculated
exactly without simulating trials. We illustrate the
calculation for the shared priority blocks
\[
\mathcal G_1=\{1\},\qquad
\mathcal G_2=\{2,3,4\},\qquad
\mathcal G_3=\{5,6\}.
\]
Under the alternative, the probability of a favorable
binary outcome is $0.40$ in both arms for endpoint 1,
and $0.40$ in control versus $0.50$ in treatment for
the remaining endpoints. Outcomes are independent
across patients and endpoints.

\paragraph{Endpoint comparison probabilities.}
For endpoint 1, the probabilities of a win, loss,
and tie are
\[
(0.40\times0.60,\;
 0.60\times0.40,\;
 0.40^2+0.60^2)
=(0.24,0.24,0.52).
\]
For each remaining endpoint, these probabilities are
\[
(0.50\times0.60,\;
 0.50\times0.40,\;
 0.50\times0.40+0.50\times0.60)
=(0.30,0.20,0.50).
\]

\paragraph{Expected within-block contributions.}
For blocks 2 and 3, enumerate the $3^{m_b}$ possible profiles. Multiply each
rule's allocation proportions by the corresponding profile probability and sum.
Independence gives each profile probability as a product of endpoint comparison
probabilities.

The resulting expected win and loss proportions are
\[
\begin{array}{lrrrr}
\hline
&\multicolumn{2}{c}{\text{Three endpoints}}
&\multicolumn{2}{c}{\text{Two endpoints}}\\
\text{Rule} & \text{Win} & \text{Loss}
            & \text{Win} & \text{Loss}\\
\hline
\text{ALL}  &0.027&0.008&0.090&0.040\\
\text{DOM}  &0.387&0.218&0.390&0.240\\
\text{RMAJ} &0.441&0.254&0.390&0.240\\
\text{SMAJ} &0.216&0.104&0.090&0.040\\
\text{COIF} &0.300&0.200&0.300&0.200\\
\text{ROT}  &0.525&0.350&0.450&0.300\\
\hline
\end{array}
\]
For each block, the expected remaining proportion
is one minus the sum of the expected win and loss proportions.

\paragraph{Propagation across blocks.}
Because the blocks contain disjoint sets of independent endpoints, the expected
contribution entering a block multiplies its expected allocation proportions.

For example, COIF produces
\[
\begin{aligned}
p_{Win}^{\mathrm{COIF}}
&=0.24+0.52(0.30)+0.52(0.50)(0.30)
=0.474,\\
p_{Loss}^{\mathrm{COIF}}
&=0.24+0.52(0.20)+0.52(0.50)(0.20)
=0.396,\\
p_{Tie}^{\mathrm{COIF}}
&=0.52(0.50)(0.50)=0.130.
\end{aligned}
\]
The resulting population CPWR is
$0.474/0.396\approx1.197$.
The same calculation applies to the other five rules.

\paragraph{Preference-reconciled blocks.}
Condition on each ordered pair of rankings, form its blocks, and enumerate the
profiles using the endpoint-specific probabilities above. This accommodates
blocks containing endpoints with different success probabilities. Average win
and loss contributions separately over the $K^2$ equally likely ranking pairs,
then take their ratio. Table~\ref{tab:sim1-targets-app} gives the targets in
Table~\ref{tab:sim1-targets} to four decimal places.

\paragraph{Null targets.}
Under the global null, treatment and control have
identical outcome and preference distributions.
Patient-reversal symmetry therefore gives equal
population win and loss contributions, yielding
a CPWR of one for every design and rule.

\begin{table}[H]
\centering
\small
\setlength{\tabcolsep}{3pt}
\caption{Exact population CPWRs under the alternative.
All null CPWRs equal one.}
\label{tab:sim1-targets-app}
\begin{tabular}{@{}lrrrrrr@{}}
\toprule
Design & ALL & DOM & RMAJ & SMAJ & COIF & ROT \\
\midrule
Shared blocks
&1.1323&1.2948&1.2951&1.2463&1.1970&1.2282\\
Shared top, $K=3$
&1.2280&1.2599&1.2611&1.2545&1.2218&1.2282\\
Shared top, $K=5$
&1.2131&1.2596&1.2621&1.2408&1.2162&1.2282\\
Shared top, $K=10$
&1.1162&1.2638&1.3039&1.2182&1.1820&1.2282\\
Unrestricted, $K=3$
&1.3624&1.3289&1.3258&1.3678&1.3039&1.2787\\
Unrestricted, $K=5$
&1.4540&1.4384&1.4300&1.4726&1.3743&1.3415\\
Unrestricted, $K=10$
&1.4639&1.6432&1.6286&1.6112&1.4013&1.3889\\
\bottomrule
\end{tabular}
\end{table}

\subsection{Performance Measures and Monte Carlo Reference Ranges}
\label{app:sim1-monte-carlo}

The two outcome scenarios, seven designs, and six sample sizes give 84
configurations of 10,000 trials each. Applying six rules gives 504 log-CPWR
summaries. Every trial yielded valid estimates and standard errors for log-CPWR,
CPNB, CPWO, and the expected win and loss contributions.

Bias is the mean estimated log-CPWR minus its exact population
target. SD denotes the empirical standard deviation across trials,
and SE denotes the mean estimated standard error. Coverage is the
proportion of nominal 95\% Wald intervals containing the relevant
population target. The two-sided level-$0.05$ Wald test of
$\operatorname{CPWR}=1$ yields type I error under the null and
power under the alternative.

For a nominal probability $p_0$ and $R=10000$ independent trials,
the approximate pointwise 95\% Monte Carlo reference range is
\[
p_0\pm z_{0.975}\sqrt{\frac{p_0(1-p_0)}{R}}.
\]
For $p_0=0.95$ or $0.05$, the Monte Carlo standard error is
$0.002179$, or approximately $0.218$ percentage points.
The resulting reference ranges are 94.572836\%--95.427164\%
for coverage and 4.572836\%--5.427164\% for type I error.
They describe simulation variation under nominal calibration;
they are not confidence intervals centered on the observed rates
or simultaneous bounds across configurations. Results for rules
applied to the same trials are dependent.

In all results tables, gray shading and a dagger flag coverage
or type I error outside these reference ranges, or power below
80\%. Flags use unrounded values. In particular, coverage of
95.43\% and type I error of 4.57\% lie just outside the respective
bounds. The 80\% power cutoff is a descriptive benchmark, not a
Monte Carlo bound or evidence that one rule estimates a common
target more efficiently than another.

For an observed rejection proportion $\widehat p$, its estimated
Monte Carlo standard error is
\[
\widehat{\operatorname{MCSE}}(\widehat p)
=\sqrt{\frac{\widehat p(1-\widehat p)}{10000}}.
\]
An observed rejection rate of 100\% means all 10,000
trials rejected. Its plug-in MCSE is zero, but this does not
establish that population power is exactly one.

\subsection{Bias, Standard Errors, and Coverage}
\label{app:sim1-calibration}

\begin{figure}[p]\centering
\includegraphics[width=\linewidth,height=0.86\textheight,keepaspectratio]{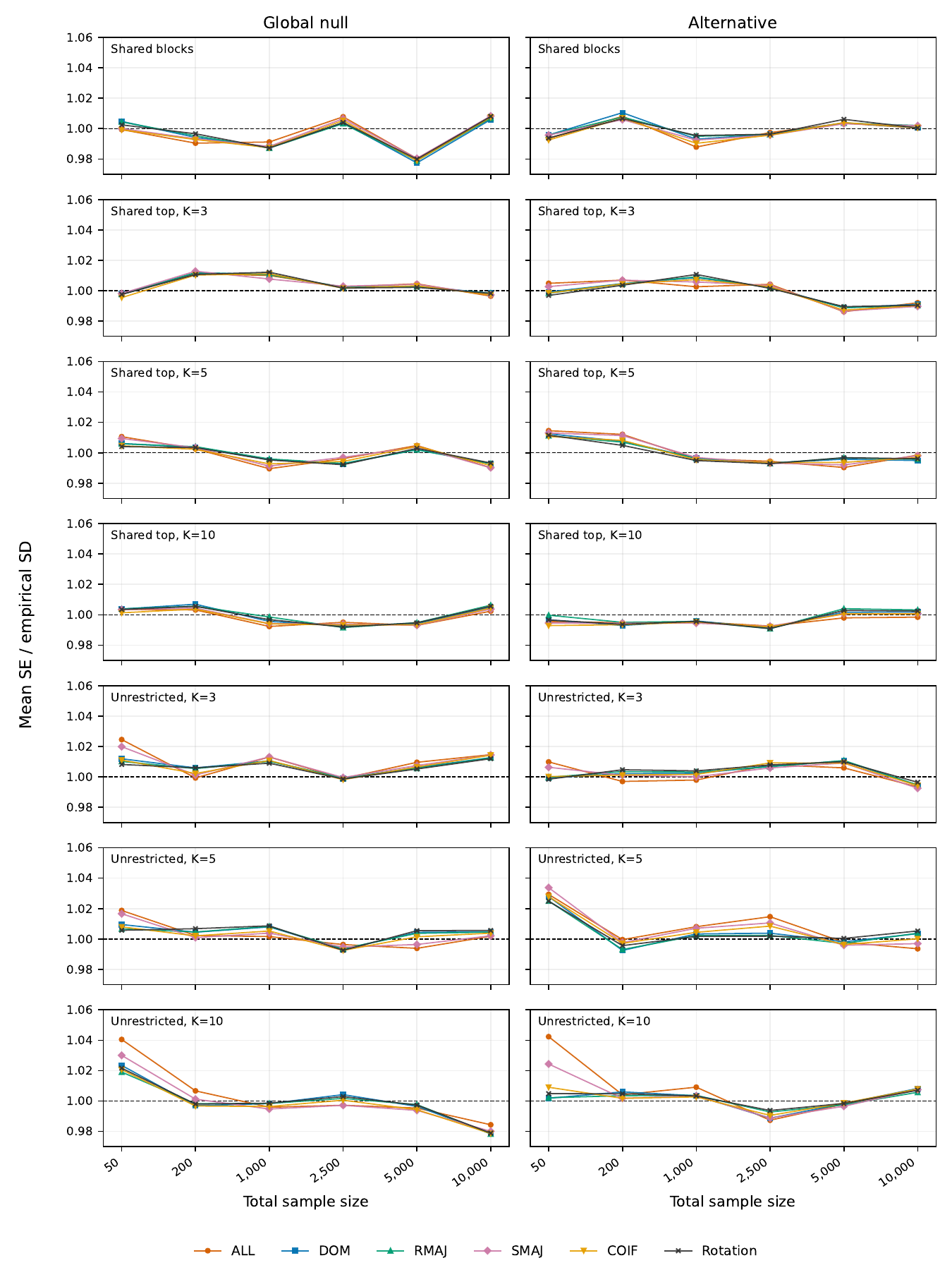}
\caption{Log-CPWR mean estimated SE divided by empirical SD under the global null and alternative. The dashed line marks one. Sample sizes are displayed at equally spaced positions.}\label{fig:sim1-se}
\end{figure}

Across all 504 log-CPWR result rows, bias ranged from $-0.002414$
to $0.014423$, with absolute bias at most $0.0413$ times empirical
SD. The largest absolute bias occurred at $N=50$; for $N\geq1000$,
it was at most $0.002082$. SE/SD ranged from $0.97744$ to $1.04234$
overall and from $0.97744$ to $1.01465$ for $N\geq200$.
Figure~\ref{fig:sim1-se} compares estimated and empirical variability.

\begin{figure}[p]\centering
\includegraphics[width=\linewidth,height=0.86\textheight,keepaspectratio]{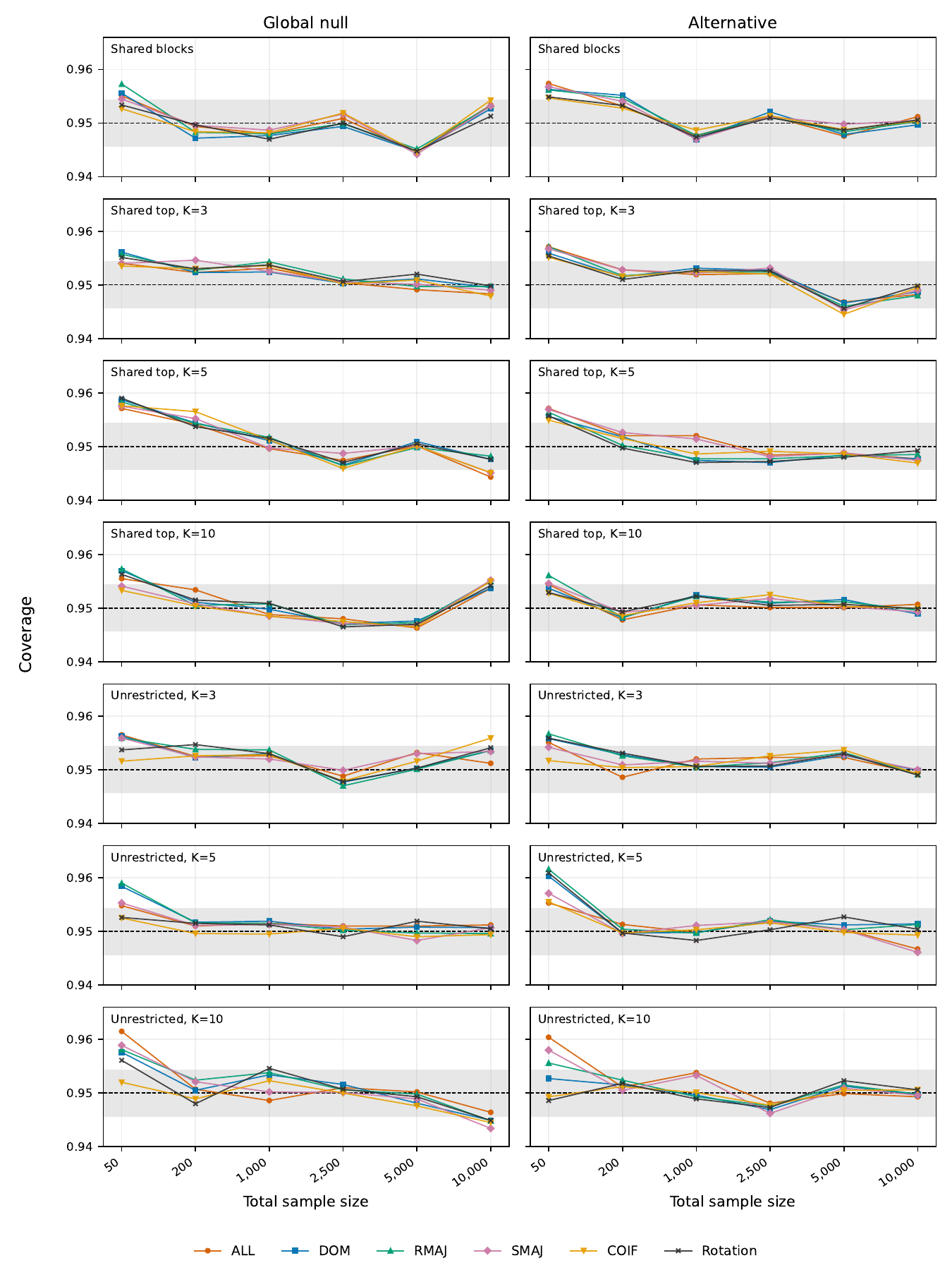}
\caption{Log-CPWR coverage under the global null and alternative. Coverage is shown as a proportion. The dashed line marks 0.95; shading is the pointwise Monte Carlo reference range $(0.94573,0.95427)$ for 10,000 trials. Sample sizes are displayed at equally spaced positions.}\label{fig:sim1-coverage}
\end{figure}

Log-CPWR coverage ranged from 94.34\% to 96.16\%
(Figure~\ref{fig:sim1-coverage}). At $N=50$, coverage was
95.16\%--96.15\% under the null and 94.86\%--96.16\% under
the alternative. Of the 84 result rows at this sample size,
64 lay outside the pointwise reference range, all above its
upper bound. For $N\geq200$, 32 of 420 result rows were outside
that range. Overall, 408 of 504 were inside it.

Coverage varied nonmonotonically. At $N=5000$, all six shared-block null
coverages fell between 94.42\% and 94.52\% on the same simulated trials. At
$N=1000$, only two lay outside the reference range, both under the null:
shared-top RMAJ at $K=3$ (95.43\%) and unrestricted ROT at $K=10$ (95.46\%).

Type I error ranged from 3.85\% to 4.84\% at $N=50$ and from 4.35\% to 5.66\%
for $N\geq200$. Under the null, a test rejects exactly when the log-CPWR
interval excludes zero, so null coverage and type I error flag the same
departures. Calibration was mildly conservative at $N=50$, with no consistent
trend across ranking-set sizes.

\subsection{Population Targets and Power}
\label{app:sim1-power-results}

Table~\ref{tab:sim1-targets} reports the exact alternative targets.
Shared-block and shared-top CPWRs ranged from $1.1162$ to $1.3039$,
whereas unrestricted CPWRs ranged from $1.2787$ to $1.6432$.
Rotation had the same target, approximately $1.2282$, under
shared blocks and all three shared-top designs, although its
sampling variability and power could differ across designs.

\begin{figure}[p]\centering
\includegraphics[width=\linewidth,height=0.86\textheight,keepaspectratio]{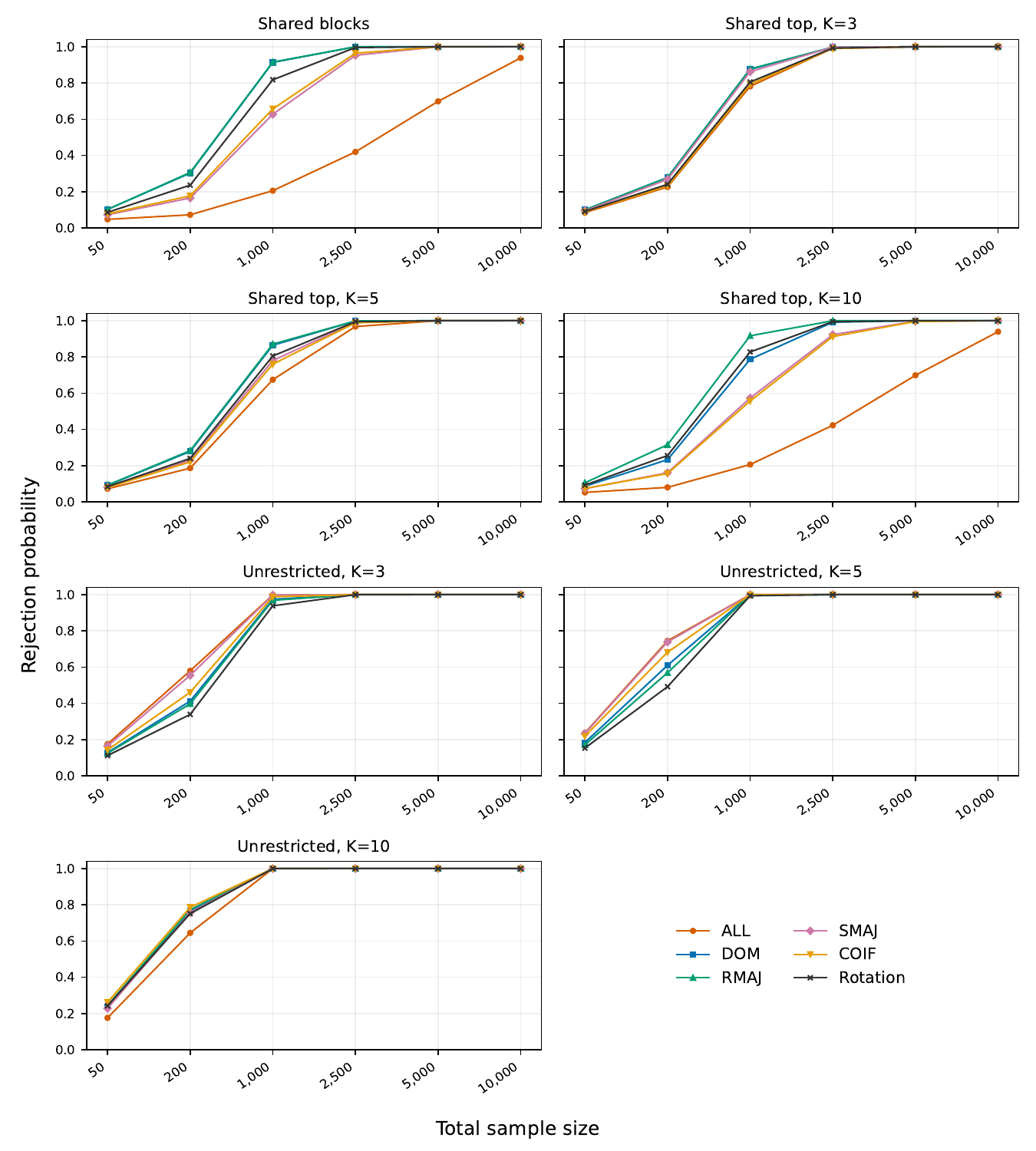}
\caption{Empirical power under the alternative, shown as a proportion. Targets differ across rules and designs. Sample sizes are displayed at equally spaced positions.}\label{fig:sim1-power}
\end{figure}

At $N=1000$ with shared blocks, power ranged from 20.54\% for ALL (CPWR
$1.13235$) to 91.56\% for RMAJ (CPWR approximately $1.295$).
Tables~\ref{tab:sim1-all}--\ref{tab:sim1-rotation} give the six rule-specific
results, and Figure~\ref{fig:sim1-power} shows the full sample-size grid. For
shared-top rankings, increasing $K$ from 3 to 10 reduced ALL's target from
$1.22803$ to $1.11620$ and power from 78.15\% to 20.59\%. Over the same designs,
RMAJ's target rose from $1.26108$ to $1.30391$ and power from 87.75\% to
91.68\%.

Unrestricted-design power at $N=1000$ ranged from 93.82\%
to 100\%. These designs allowed endpoints benefiting from
treatment to enter higher-priority comparisons. At $N=10000$,
all trials rejected for every combination except ALL with
shared blocks (93.85\%) and shared-top $K=10$ (93.92\%).
Differences across rules and designs involve different
estimands and should not be interpreted as efficiency
comparisons for a common target.

\subsection{Other Win Summaries}
\label{app:sim1-other-summaries}

\begin{figure}[p]\centering
\includegraphics[width=\linewidth,height=0.86\textheight,keepaspectratio]{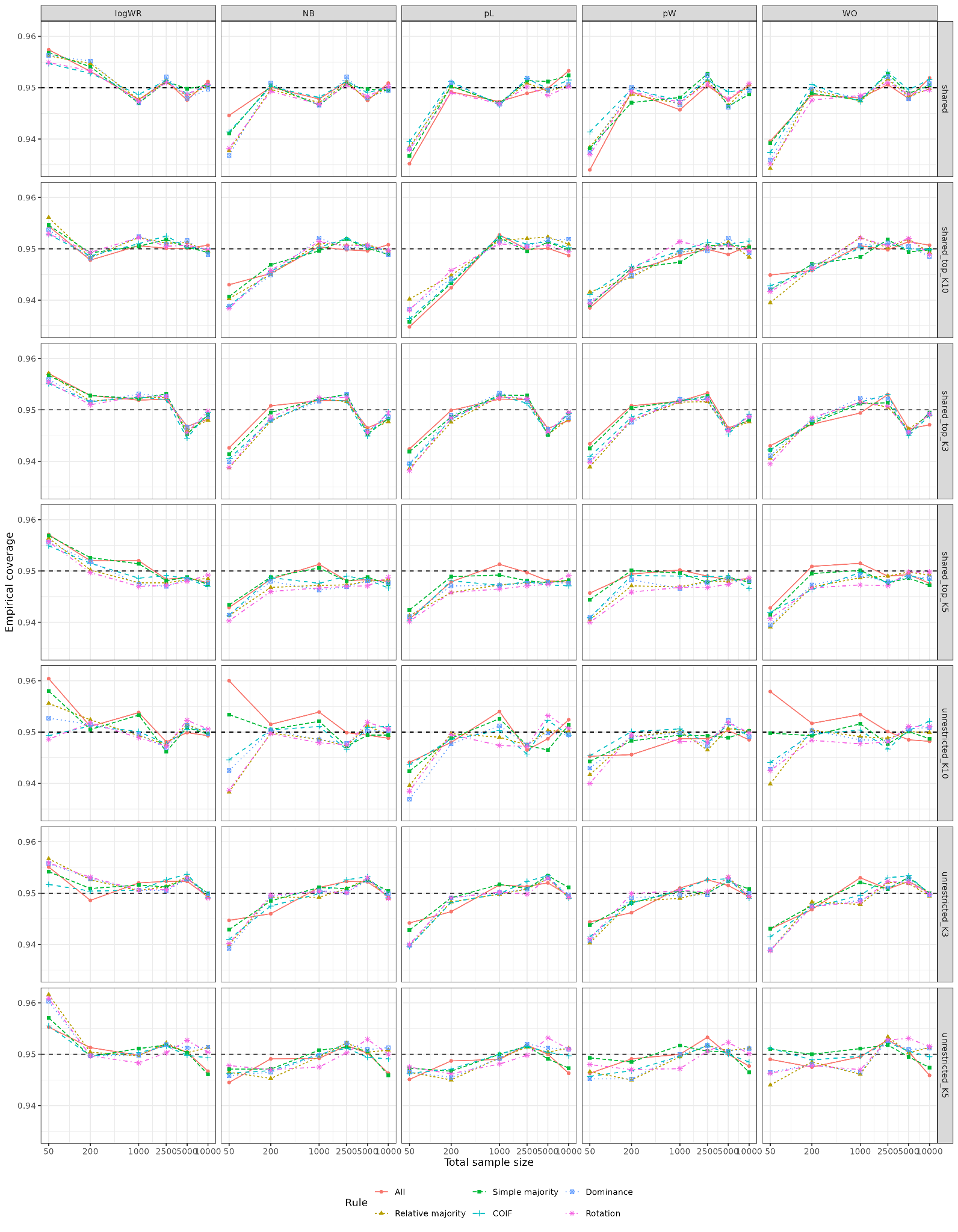}
\caption{Coverage under the alternative for log-CPWR, CPNB, expected loss and win contributions, and CPWO (panel labels logWR, NB, pL, pW, and WO, respectively). Coverage is shown as a proportion; the dashed line marks nominal 95\% coverage. The horizontal axis is logarithmic.}\label{fig:sim1-original-coverage}
\end{figure}

\begin{figure}[p]\centering
\includegraphics[width=\linewidth,height=0.86\textheight,keepaspectratio]{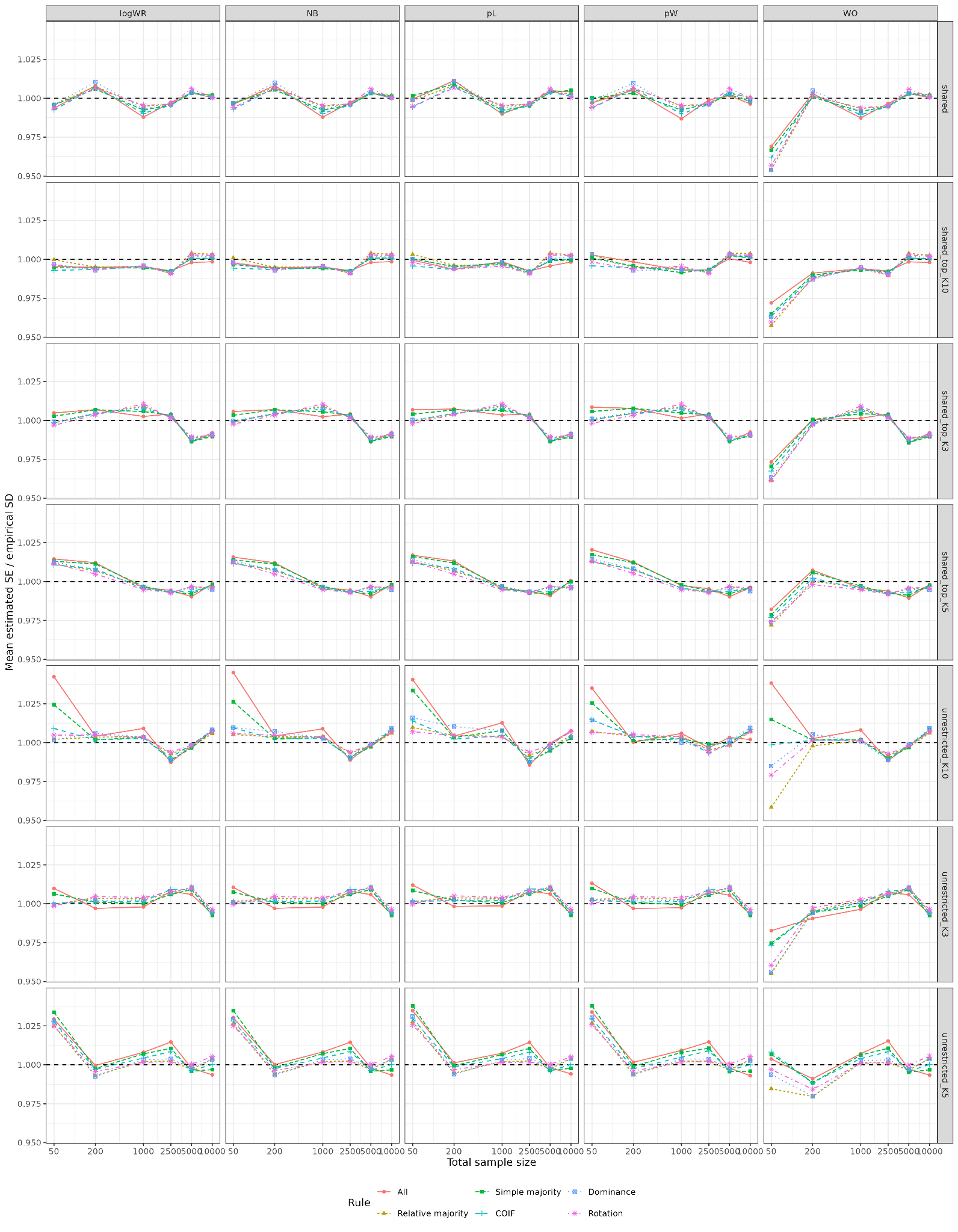}
\caption{SE/SD under the alternative for log-CPWR, CPNB, expected loss and win contributions, and CPWO (panel labels logWR, NB, pL, pW, and WO, respectively). The dashed line marks one. The horizontal axis is logarithmic.}\label{fig:sim1-original-se}
\end{figure}

Figures~\ref{fig:sim1-original-coverage} and
\ref{fig:sim1-original-se} show alternative-scenario diagnostics
for log-CPWR, CPNB, CPWO, and the expected win and loss
contributions $p_{Win}^\psi$ and $p_{Loss}^\psi$.
Intervals for the latter four summaries use their untransformed
scales. The numerical ranges below include both outcome scenarios.

At $N=50$, coverage ranged from 93.68\% to 96.01\% for CPNB,
93.43\% to 96.06\% for CPWO, 93.36\% to 94.90\% for the
expected loss contribution, and 93.31\% to 94.93\% for the
expected win contribution. CPWO SE/SD ranged from $0.9540$
to $1.0382$ at that sample size. Thus, near-nominal log-CPWR
performance does not imply identical small-sample behavior
for all summaries. For $N\geq200$, coverage across these
four summaries ranged from 94.24\% to 95.62\%.

\subsection{Graphical Results}
\label{app:sim1-figures}
\clearpage
\clearpage
\clearpage
\clearpage
\clearpage
\clearpage
\subsection{Rule-Specific Log-CPWR Results}
\label{app:sim1-complete-results}

Tables~\ref{tab:sim1-all}--\ref{tab:sim1-rotation} report exact CPWR targets,
coverage at $N=50$ and $1000$, and log-CPWR bias, SE/SD, and rejection at
$N=1000$. Bias is displayed in units of $10^{-3}$ and rates as percentages.
Flags use the unrounded values and criteria in
Appendix~\ref{app:sim1-monte-carlo}. Figures in Appendix~\ref{app:sim1-figures}
cover all six sample sizes.

\begin{table}[!htbp]
\centering\footnotesize\setlength{\tabcolsep}{2.50pt}
\caption{Simulation 1: ALL. True CPWRs are calculated exactly (Appendix~\ref{app:sim1-exact-cpwr}) and rounded to two decimals. Each scenario uses 10,000 trials. Bias is on the log-CPWR scale and multiplied by $10^3$. SE/SD compares mean estimated SE with empirical SD. The last column gives type I error under the null and power under the alternative. Rates are percentages. Gray cells and daggers flag coverage outside 94.57\%--95.43\%, type I error outside 4.57\%--5.43\%, or power below 80.00\%; flags use unrounded values.}
\label{tab:sim1-all}
\begin{tabular}{@{}llrrrrrr@{}}
\toprule
& & \shortstack{True\\CPWR} & \multicolumn{2}{c}{Coverage (\%)} & \shortstack{Bias\\$\times10^3$} & SE/SD & \shortstack{Type I error /\\power (\%)} \\
\cmidrule(lr){4-5}
Design & Scenario & & $N=50$ & $N=1000$ & $N=1000$ & $N=1000$ & $N=1000$ \\
\midrule
Shared blocks & Null & 1.00 & \cellcolor{gray!20}95.51$^{\dagger}$ & 94.80 & -2.08 & 0.99 & 5.20 \\
 & Alternative & 1.13 & \cellcolor{gray!20}95.74$^{\dagger}$ & 94.77 & 1.93 & 0.99 & \cellcolor{gray!20}20.54$^{\dagger}$ \\
\addlinespace
Shared top, $K=3$ & Null & 1.00 & 95.40 & 95.31 & 0.28 & 1.01 & 4.69 \\
 & Alternative & 1.23 & \cellcolor{gray!20}95.71$^{\dagger}$ & 95.19 & -0.52 & 1.00 & \cellcolor{gray!20}78.15$^{\dagger}$ \\
\addlinespace
Shared top, $K=5$ & Null & 1.00 & \cellcolor{gray!20}95.71$^{\dagger}$ & 94.96 & 1.58 & 0.99 & 5.04 \\
 & Alternative & 1.21 & \cellcolor{gray!20}95.71$^{\dagger}$ & 95.20 & 1.59 & 1.00 & \cellcolor{gray!20}67.44$^{\dagger}$ \\
\addlinespace
Shared top, $K=10$ & Null & 1.00 & \cellcolor{gray!20}95.55$^{\dagger}$ & 94.88 & -0.48 & 0.99 & 5.12 \\
 & Alternative & 1.12 & \cellcolor{gray!20}95.44$^{\dagger}$ & 95.06 & 1.30 & 1.00 & \cellcolor{gray!20}20.59$^{\dagger}$ \\
\addlinespace
Unrestricted, $K=3$ & Null & 1.00 & \cellcolor{gray!20}95.65$^{\dagger}$ & 95.26 & -0.03 & 1.01 & 4.74 \\
 & Alternative & 1.36 & \cellcolor{gray!20}95.51$^{\dagger}$ & 95.20 & 0.13 & 1.00 & 99.81 \\
\addlinespace
Unrestricted, $K=5$ & Null & 1.00 & \cellcolor{gray!20}95.48$^{\dagger}$ & 95.15 & 0.62 & 1.00 & 4.85 \\
 & Alternative & 1.45 & \cellcolor{gray!20}95.53$^{\dagger}$ & 94.98 & -0.56 & 1.01 & 100.00 \\
\addlinespace
Unrestricted, $K=10$ & Null & 1.00 & \cellcolor{gray!20}96.15$^{\dagger}$ & 94.86 & 0.91 & 1.00 & 5.14 \\
 & Alternative & 1.46 & \cellcolor{gray!20}96.04$^{\dagger}$ & 95.38 & -0.27 & 1.01 & 99.98 \\
\bottomrule
\end{tabular}
\end{table}

\begin{table}[!htbp]
\centering\footnotesize\setlength{\tabcolsep}{2.50pt}
\caption{Simulation 1: Dominance. True CPWRs are calculated exactly (Appendix~\ref{app:sim1-exact-cpwr}) and rounded to two decimals. Each scenario uses 10,000 trials. Bias is on the log-CPWR scale and multiplied by $10^3$. SE/SD compares mean estimated SE with empirical SD. The last column gives type I error under the null and power under the alternative. Rates are percentages. Gray cells and daggers flag coverage outside 94.57\%--95.43\%, type I error outside 4.57\%--5.43\%, or power below 80.00\%; flags use unrounded values.}
\label{tab:sim1-dominance}
\begin{tabular}{@{}llrrrrrr@{}}
\toprule
& & \shortstack{True\\CPWR} & \multicolumn{2}{c}{Coverage (\%)} & \shortstack{Bias\\$\times10^3$} & SE/SD & \shortstack{Type I error /\\power (\%)} \\
\cmidrule(lr){4-5}
Design & Scenario & & $N=50$ & $N=1000$ & $N=1000$ & $N=1000$ & $N=1000$ \\
\midrule
Shared blocks & Null & 1.00 & \cellcolor{gray!20}95.56$^{\dagger}$ & 94.77 & -0.86 & 0.99 & 5.23 \\
 & Alternative & 1.29 & \cellcolor{gray!20}95.63$^{\dagger}$ & 94.70 & 1.48 & 0.99 & 91.35 \\
\addlinespace
Shared top, $K=3$ & Null & 1.00 & \cellcolor{gray!20}95.61$^{\dagger}$ & 95.24 & 0.07 & 1.01 & 4.76 \\
 & Alternative & 1.26 & \cellcolor{gray!20}95.59$^{\dagger}$ & 95.31 & -0.48 & 1.01 & 87.52 \\
\addlinespace
Shared top, $K=5$ & Null & 1.00 & \cellcolor{gray!20}95.87$^{\dagger}$ & 95.11 & 1.35 & 1.00 & 4.89 \\
 & Alternative & 1.26 & \cellcolor{gray!20}95.56$^{\dagger}$ & 94.74 & 1.46 & 1.00 & 86.45 \\
\addlinespace
Shared top, $K=10$ & Null & 1.00 & \cellcolor{gray!20}95.70$^{\dagger}$ & 94.98 & -0.33 & 1.00 & 5.02 \\
 & Alternative & 1.26 & 95.37 & 95.24 & 1.24 & 1.00 & \cellcolor{gray!20}78.71$^{\dagger}$ \\
\addlinespace
Unrestricted, $K=3$ & Null & 1.00 & \cellcolor{gray!20}95.63$^{\dagger}$ & 95.30 & 0.21 & 1.01 & 4.70 \\
 & Alternative & 1.33 & \cellcolor{gray!20}95.58$^{\dagger}$ & 95.06 & -0.67 & 1.00 & 97.44 \\
\addlinespace
Unrestricted, $K=5$ & Null & 1.00 & \cellcolor{gray!20}95.84$^{\dagger}$ & 95.19 & 0.49 & 1.01 & 4.81 \\
 & Alternative & 1.44 & \cellcolor{gray!20}96.03$^{\dagger}$ & 94.98 & -0.10 & 1.00 & 99.94 \\
\addlinespace
Unrestricted, $K=10$ & Null & 1.00 & \cellcolor{gray!20}95.76$^{\dagger}$ & 95.34 & 0.69 & 1.00 & 4.66 \\
 & Alternative & 1.64 & 95.27 & 94.96 & 0.71 & 1.00 & 100.00 \\
\bottomrule
\end{tabular}
\end{table}

\begin{table}[!htbp]
\centering\footnotesize\setlength{\tabcolsep}{2.50pt}
\caption{Simulation 1: Relative majority. True CPWRs are calculated exactly (Appendix~\ref{app:sim1-exact-cpwr}) and rounded to two decimals. Each scenario uses 10,000 trials. Bias is on the log-CPWR scale and multiplied by $10^3$. SE/SD compares mean estimated SE with empirical SD. The last column gives type I error under the null and power under the alternative. Rates are percentages. Gray cells and daggers flag coverage outside 94.57\%--95.43\%, type I error outside 4.57\%--5.43\%, or power below 80.00\%; flags use unrounded values.}
\label{tab:sim1-relative-majority}
\begin{tabular}{@{}llrrrrrr@{}}
\toprule
& & \shortstack{True\\CPWR} & \multicolumn{2}{c}{Coverage (\%)} & \shortstack{Bias\\$\times10^3$} & SE/SD & \shortstack{Type I error /\\power (\%)} \\
\cmidrule(lr){4-5}
Design & Scenario & & $N=50$ & $N=1000$ & $N=1000$ & $N=1000$ & $N=1000$ \\
\midrule
Shared blocks & Null & 1.00 & \cellcolor{gray!20}95.73$^{\dagger}$ & 94.80 & -0.83 & 0.99 & 5.20 \\
 & Alternative & 1.30 & \cellcolor{gray!20}95.62$^{\dagger}$ & 94.77 & 1.41 & 0.99 & 91.56 \\
\addlinespace
Shared top, $K=3$ & Null & 1.00 & \cellcolor{gray!20}95.57$^{\dagger}$ & \cellcolor{gray!20}95.43$^{\dagger}$ & 0.04 & 1.01 & \cellcolor{gray!20}4.57$^{\dagger}$ \\
 & Alternative & 1.26 & \cellcolor{gray!20}95.71$^{\dagger}$ & 95.24 & -0.41 & 1.01 & 87.75 \\
\addlinespace
Shared top, $K=5$ & Null & 1.00 & \cellcolor{gray!20}95.83$^{\dagger}$ & 95.17 & 1.30 & 1.00 & 4.83 \\
 & Alternative & 1.26 & \cellcolor{gray!20}95.64$^{\dagger}$ & 94.77 & 1.44 & 1.00 & 87.08 \\
\addlinespace
Shared top, $K=10$ & Null & 1.00 & \cellcolor{gray!20}95.73$^{\dagger}$ & 95.08 & -0.26 & 1.00 & 4.92 \\
 & Alternative & 1.30 & \cellcolor{gray!20}95.61$^{\dagger}$ & 95.22 & 1.31 & 1.00 & 91.68 \\
\addlinespace
Unrestricted, $K=3$ & Null & 1.00 & \cellcolor{gray!20}95.59$^{\dagger}$ & 95.37 & 0.22 & 1.01 & 4.63 \\
 & Alternative & 1.33 & \cellcolor{gray!20}95.67$^{\dagger}$ & 95.05 & -0.69 & 1.00 & 96.86 \\
\addlinespace
Unrestricted, $K=5$ & Null & 1.00 & \cellcolor{gray!20}95.90$^{\dagger}$ & 95.15 & 0.54 & 1.01 & 4.85 \\
 & Alternative & 1.43 & \cellcolor{gray!20}96.16$^{\dagger}$ & 94.97 & -0.13 & 1.00 & 99.82 \\
\addlinespace
Unrestricted, $K=10$ & Null & 1.00 & \cellcolor{gray!20}95.81$^{\dagger}$ & 95.38 & 0.16 & 1.00 & 4.62 \\
 & Alternative & 1.63 & \cellcolor{gray!20}95.56$^{\dagger}$ & 94.93 & 0.95 & 1.00 & 100.00 \\
\bottomrule
\end{tabular}
\end{table}

\begin{table}[!htbp]
\centering\footnotesize\setlength{\tabcolsep}{2.50pt}
\caption{Simulation 1: Simple majority. True CPWRs are calculated exactly (Appendix~\ref{app:sim1-exact-cpwr}) and rounded to two decimals. Each scenario uses 10,000 trials. Bias is on the log-CPWR scale and multiplied by $10^3$. SE/SD compares mean estimated SE with empirical SD. The last column gives type I error under the null and power under the alternative. Rates are percentages. Gray cells and daggers flag coverage outside 94.57\%--95.43\%, type I error outside 4.57\%--5.43\%, or power below 80.00\%; flags use unrounded values.}
\label{tab:sim1-simple-majority}
\begin{tabular}{@{}llrrrrrr@{}}
\toprule
& & \shortstack{True\\CPWR} & \multicolumn{2}{c}{Coverage (\%)} & \shortstack{Bias\\$\times10^3$} & SE/SD & \shortstack{Type I error /\\power (\%)} \\
\cmidrule(lr){4-5}
Design & Scenario & & $N=50$ & $N=1000$ & $N=1000$ & $N=1000$ & $N=1000$ \\
\midrule
Shared blocks & Null & 1.00 & \cellcolor{gray!20}95.45$^{\dagger}$ & 94.87 & -1.44 & 0.99 & 5.13 \\
 & Alternative & 1.25 & \cellcolor{gray!20}95.68$^{\dagger}$ & 94.70 & 1.74 & 0.99 & \cellcolor{gray!20}62.74$^{\dagger}$ \\
\addlinespace
Shared top, $K=3$ & Null & 1.00 & 95.40 & 95.25 & 0.14 & 1.01 & 4.75 \\
 & Alternative & 1.25 & \cellcolor{gray!20}95.67$^{\dagger}$ & 95.22 & -0.46 & 1.01 & 86.25 \\
\addlinespace
Shared top, $K=5$ & Null & 1.00 & \cellcolor{gray!20}95.75$^{\dagger}$ & 94.97 & 1.52 & 0.99 & 5.03 \\
 & Alternative & 1.24 & \cellcolor{gray!20}95.69$^{\dagger}$ & 95.14 & 1.61 & 1.00 & \cellcolor{gray!20}77.98$^{\dagger}$ \\
\addlinespace
Shared top, $K=10$ & Null & 1.00 & 95.41 & 94.85 & -0.38 & 0.99 & 5.15 \\
 & Alternative & 1.22 & \cellcolor{gray!20}95.46$^{\dagger}$ & 95.05 & 1.42 & 0.99 & \cellcolor{gray!20}57.33$^{\dagger}$ \\
\addlinespace
Unrestricted, $K=3$ & Null & 1.00 & \cellcolor{gray!20}95.59$^{\dagger}$ & 95.20 & 0.03 & 1.01 & 4.80 \\
 & Alternative & 1.37 & 95.42 & 95.16 & -0.01 & 1.00 & 99.73 \\
\addlinespace
Unrestricted, $K=5$ & Null & 1.00 & \cellcolor{gray!20}95.53$^{\dagger}$ & 95.13 & 0.64 & 1.00 & 4.87 \\
 & Alternative & 1.47 & \cellcolor{gray!20}95.71$^{\dagger}$ & 95.11 & -0.38 & 1.01 & 100.00 \\
\addlinespace
Unrestricted, $K=10$ & Null & 1.00 & \cellcolor{gray!20}95.89$^{\dagger}$ & 95.02 & 0.82 & 0.99 & 4.98 \\
 & Alternative & 1.61 & \cellcolor{gray!20}95.80$^{\dagger}$ & 95.33 & 0.21 & 1.00 & 100.00 \\
\bottomrule
\end{tabular}
\end{table}

\begin{table}[!htbp]
\centering\footnotesize\setlength{\tabcolsep}{2.50pt}
\caption{Simulation 1: COIF. True CPWRs are calculated exactly (Appendix~\ref{app:sim1-exact-cpwr}) and rounded to two decimals. Each scenario uses 10,000 trials. Bias is on the log-CPWR scale and multiplied by $10^3$. SE/SD compares mean estimated SE with empirical SD. The last column gives type I error under the null and power under the alternative. Rates are percentages. Gray cells and daggers flag coverage outside 94.57\%--95.43\%, type I error outside 4.57\%--5.43\%, or power below 80.00\%; flags use unrounded values.}
\label{tab:sim1-coif}
\begin{tabular}{@{}llrrrrrr@{}}
\toprule
& & \shortstack{True\\CPWR} & \multicolumn{2}{c}{Coverage (\%)} & \shortstack{Bias\\$\times10^3$} & SE/SD & \shortstack{Type I error /\\power (\%)} \\
\cmidrule(lr){4-5}
Design & Scenario & & $N=50$ & $N=1000$ & $N=1000$ & $N=1000$ & $N=1000$ \\
\midrule
Shared blocks & Null & 1.00 & 95.27 & 94.82 & -1.07 & 0.99 & 5.18 \\
 & Alternative & 1.20 & \cellcolor{gray!20}95.47$^{\dagger}$ & 94.87 & 1.33 & 0.99 & \cellcolor{gray!20}65.70$^{\dagger}$ \\
\addlinespace
Shared top, $K=3$ & Null & 1.00 & 95.35 & 95.36 & 0.14 & 1.01 & 4.64 \\
 & Alternative & 1.22 & \cellcolor{gray!20}95.51$^{\dagger}$ & 95.25 & -0.47 & 1.01 & \cellcolor{gray!20}79.35$^{\dagger}$ \\
\addlinespace
Shared top, $K=5$ & Null & 1.00 & \cellcolor{gray!20}95.76$^{\dagger}$ & 95.12 & 1.33 & 0.99 & 4.88 \\
 & Alternative & 1.22 & \cellcolor{gray!20}95.49$^{\dagger}$ & 94.86 & 1.37 & 1.00 & \cellcolor{gray!20}76.00$^{\dagger}$ \\
\addlinespace
Shared top, $K=10$ & Null & 1.00 & 95.33 & 94.85 & -0.35 & 0.99 & 5.15 \\
 & Alternative & 1.18 & 95.28 & 95.10 & 1.12 & 1.00 & \cellcolor{gray!20}55.67$^{\dagger}$ \\
\addlinespace
Unrestricted, $K=3$ & Null & 1.00 & 95.16 & 95.28 & 0.07 & 1.01 & 4.72 \\
 & Alternative & 1.30 & 95.17 & 95.06 & -0.37 & 1.00 & 98.82 \\
\addlinespace
Unrestricted, $K=5$ & Null & 1.00 & 95.25 & 94.95 & 0.40 & 1.01 & 5.05 \\
 & Alternative & 1.37 & \cellcolor{gray!20}95.55$^{\dagger}$ & 95.03 & -0.43 & 1.00 & 99.99 \\
\addlinespace
Unrestricted, $K=10$ & Null & 1.00 & 95.20 & 95.23 & 0.45 & 1.00 & 4.77 \\
 & Alternative & 1.40 & 94.93 & 95.01 & 0.32 & 1.00 & 100.00 \\
\bottomrule
\end{tabular}
\end{table}

\begin{table}[!htbp]
\centering\footnotesize\setlength{\tabcolsep}{2.50pt}
\caption{Simulation 1: Rotation. True CPWRs are calculated exactly (Appendix~\ref{app:sim1-exact-cpwr}) and rounded to two decimals. Each scenario uses 10,000 trials. Bias is on the log-CPWR scale and multiplied by $10^3$. SE/SD compares mean estimated SE with empirical SD. The last column gives type I error under the null and power under the alternative. Rates are percentages. Gray cells and daggers flag coverage outside 94.57\%--95.43\%, type I error outside 4.57\%--5.43\%, or power below 80.00\%; flags use unrounded values.}
\label{tab:sim1-rotation}
\begin{tabular}{@{}llrrrrrr@{}}
\toprule
& & \shortstack{True\\CPWR} & \multicolumn{2}{c}{Coverage (\%)} & \shortstack{Bias\\$\times10^3$} & SE/SD & \shortstack{Type I error /\\power (\%)} \\
\cmidrule(lr){4-5}
Design & Scenario & & $N=50$ & $N=1000$ & $N=1000$ & $N=1000$ & $N=1000$ \\
\midrule
Shared blocks & Null & 1.00 & 95.34 & 94.70 & -0.63 & 0.99 & 5.30 \\
 & Alternative & 1.23 & \cellcolor{gray!20}95.49$^{\dagger}$ & 94.74 & 1.30 & 1.00 & 81.78 \\
\addlinespace
Shared top, $K=3$ & Null & 1.00 & \cellcolor{gray!20}95.51$^{\dagger}$ & 95.37 & 0.05 & 1.01 & 4.63 \\
 & Alternative & 1.23 & \cellcolor{gray!20}95.54$^{\dagger}$ & 95.27 & -0.42 & 1.01 & 80.55 \\
\addlinespace
Shared top, $K=5$ & Null & 1.00 & \cellcolor{gray!20}95.90$^{\dagger}$ & 95.15 & 1.24 & 1.00 & 4.85 \\
 & Alternative & 1.23 & \cellcolor{gray!20}95.57$^{\dagger}$ & 94.70 & 1.31 & 0.99 & 80.51 \\
\addlinespace
Shared top, $K=10$ & Null & 1.00 & \cellcolor{gray!20}95.63$^{\dagger}$ & 95.09 & -0.26 & 1.00 & 4.91 \\
 & Alternative & 1.23 & 95.29 & 95.22 & 1.00 & 1.00 & 82.74 \\
\addlinespace
Unrestricted, $K=3$ & Null & 1.00 & 95.37 & 95.30 & 0.18 & 1.01 & 4.70 \\
 & Alternative & 1.28 & \cellcolor{gray!20}95.59$^{\dagger}$ & 95.06 & -0.76 & 1.00 & 93.82 \\
\addlinespace
Unrestricted, $K=5$ & Null & 1.00 & 95.26 & 95.12 & 0.25 & 1.01 & 4.88 \\
 & Alternative & 1.34 & \cellcolor{gray!20}96.09$^{\dagger}$ & 94.83 & -0.19 & 1.00 & 99.38 \\
\addlinespace
Unrestricted, $K=10$ & Null & 1.00 & \cellcolor{gray!20}95.61$^{\dagger}$ & \cellcolor{gray!20}95.46$^{\dagger}$ & 0.29 & 1.00 & \cellcolor{gray!20}4.54$^{\dagger}$ \\
 & Alternative & 1.39 & 94.86 & 94.89 & 0.59 & 1.00 & 100.00 \\
\bottomrule
\end{tabular}
\end{table}

\clearpage

\section{Simulation 2: Population Illustration Details}
\label{app:sim2-details}

We approximate the population contributions in Section~\ref{sec:simulation2}
using independent reference pairs.

\subsection{Data-generating model and comparisons}

For each treated--control reference pair, generate independent vectors
\[
\mathbf Y^T\sim\mathcal N_M(\boldsymbol\tau,\Sigma_\rho),
\qquad
\mathbf Y^C\sim\mathcal N_M(\mathbf 0,\Sigma_\rho),
\]
where $\Sigma_\rho$ has unit diagonal entries and all off-diagonal
entries equal to $\rho=0.3$. The treatment effect vector
$\boldsymbol\tau$ consists of endpoint-specific mean differences;
larger endpoint values are favorable. A single-endpoint comparison
uses the fixed margin $\delta=0.5$:
\[
\phi_k(\mathbf Y^T,\mathbf Y^C)=
\begin{cases}
+1,&Y_k^T-Y_k^C>\delta,\\
-1,&Y_k^T-Y_k^C<-\delta,\\
0,&|Y_k^T-Y_k^C|\leq\delta.
\end{cases}
\]
Since outcomes are fully observed, endpoint ties arise from
the margin, not from censoring or missing data. The value $0.5$ is a
stylized comparison margin, not a clinically validated cutoff.

The two configurations are
\[
\begin{aligned}
\text{One block:}\quad
&\mathcal G_1=\{1,2,3\},
&&\boldsymbol\tau=(0.4,0.4,-0.8),\\
\text{Two blocks:}\quad
&\mathcal G_1=\{1,2,3\}\succ\mathcal G_2=\{4\},
&&\boldsymbol\tau=(0.4,0.4,0.4,-0.8).
\end{aligned}
\]
Each scenario uses the same comparisons across rules and ends after the
indicated blocks. In the two-block scenario, all six rules agree on the
singleton endpoint.

\subsection{Population-target calculation}

Independence of the treated and control reference participants gives
\[
\mathbf D=\mathbf Y^T-\mathbf Y^C
\sim\mathcal N_M(\boldsymbol\tau,2\Sigma_\rho).
\]
For each scenario, we draw $M_{\mathrm{ref}}=2{,}000{,}000$ independent
difference vectors and apply all six rules to each resulting profile.

Write $(W^\psi,L^\psi,T^\psi)$ for the final win, loss, and tie
contributions for one reference pair. The targets are
\[
\begin{aligned}
p_{Win}^\psi&=\mathbb E(W^\psi),
& p_{Loss}^\psi&=\mathbb E(L^\psi),
& p_{Tie}^\psi&=\mathbb E(T^\psi),\\
\operatorname{CPWR}^\psi&=\frac{p_{Win}^\psi}{p_{Loss}^\psi},
&\operatorname{CPNB}^\psi&=p_{Win}^\psi-p_{Loss}^\psi.
\end{aligned}
\]
All final contributions are nonnegative and sum to one for each
pair, including under fractional rules. We estimate expectations
using their averages across independent reference pairs, then form
the corresponding CPWR and CPNB.

The reference Monte Carlo standard error for estimated CPNB is
\[
\widehat{\operatorname{MCSE}}(\widehat{\operatorname{CPNB}}^\psi)
=\sqrt{\frac{\widehat{\operatorname{Var}}(W^\psi-L^\psi)}
                 {M_{\mathrm{ref}}}},
\]
and the delta-method Monte Carlo variance for the log-CPWR is
\[
\widehat{\operatorname{MCSE}}^2(\widehat{\log\operatorname{CPWR}}^\psi)
=\frac{1}{M_{\mathrm{ref}}}
\left\{
\frac{\widehat{\operatorname{Var}}(W^\psi)}{(\widehat p_{Win}^\psi)^2}
+\frac{\widehat{\operatorname{Var}}(L^\psi)}{(\widehat p_{Loss}^\psi)^2}
-\frac{2\widehat{\operatorname{Cov}}(W^\psi,L^\psi)}
{\widehat p_{Win}^\psi\widehat p_{Loss}^\psi}
\right\}.
\]
The R implementation uses empirical second moments with divisor
$M_{\mathrm{ref}}$. These MCSEs quantify the numerical uncertainty in the
population approximations.

\subsection{Within-block disagreement}

In the single block, the directions of the two small favorable effects and the
larger unfavorable effect compete. ALL and DOM yield CPWRs below one, RMAJ,
SMAJ, and COIF yield values above one, and ROT is close to neutral.
Table~\ref{tab:sim2-one-block-details} gives the underlying contributions and
CPNB Monte Carlo errors.

\begin{table}[!htbp]
\centering\small
\setlength{\tabcolsep}{4pt}
\caption{Simulation 2: Expected final contributions for the
single co-priority block with
$\boldsymbol\tau=(0.4,0.4,-0.8)$.}
\label{tab:sim2-one-block-details}
\begin{tabular}{@{}lrrrrrr@{}}
\toprule
Rule & $p_{Win}$ & $p_{Loss}$ & $p_{Tie}$
     & CPWR & CPNB & MCSE(CPNB) \\
\midrule
ALL  & 0.0814 & 0.0832 & 0.8354 & 0.978 & -0.0019 & 0.00029 \\
DOM  & 0.2759 & 0.2820 & 0.4421 & 0.978 & -0.0061 & 0.00053 \\
RMAJ & 0.4111 & 0.3944 & 0.1945 & 1.043 & +0.0168 & 0.00063 \\
SMAJ & 0.3401 & 0.3183 & 0.3416 & 1.068 & +0.0217 & 0.00057 \\
COIF & 0.3742 & 0.3696 & 0.2563 & 1.012 & +0.0046 & 0.00040 \\
ROT  & 0.4923 & 0.4908 & 0.0169 & 1.003 & +0.0015 & 0.00054 \\
\bottomrule
\end{tabular}
\par\smallskip
\begin{minipage}{0.97\linewidth}\footnotesize
The reported MCSEs concern independent-reference-pair approximation.
For ROT, the estimated CPNB is $0.001518$ (MCSE $0.000541$),
so the positive contrast is small even though its magnitude exceeds
the reference MCSE. Values are rounded after calculation.
\end{minipage}
\end{table}

For profile $(+1,+1,-1)$, both unanimity rules leave a tie, both majority rules
assign a win, and both fractional rules allocate $(2/3,1/3,0)$. The population
differences arise by averaging over all profiles.

\subsection{Propagation to a lower-priority block}

For two ordered blocks, let
$q_{Win,b}^\psi$, $q_{Loss,b}^\psi$, and
$q_{Remain,b}^\psi$ be the allocations made within block $b$.
The portion remaining after block 1 enters block 2 and is given by
\[
R_2^\psi=q_{Remain,1}^\psi,
\qquad r_2^\psi=\mathbb E(R_2^\psi).
\]
The final allocations satisfy
\[
\begin{aligned}
W^\psi&=q_{Win,1}^\psi+R_2^\psi q_{Win,2}^\psi,\\
L^\psi&=q_{Loss,1}^\psi+R_2^\psi q_{Loss,2}^\psi,\\
T^\psi&=R_2^\psi q_{Remain,2}^\psi.
\end{aligned}
\]
Accordingly, the population net benefit decomposes as
\[
\begin{aligned}
\operatorname{CPNB}^\psi
&=\nu_1^\psi+\nu_2^\psi,\\
\nu_1^\psi
&=\mathbb E(q_{Win,1}^\psi-q_{Loss,1}^\psi),\\
\nu_2^\psi
&=\mathbb E\!\left[R_2^\psi
(q_{Win,2}^\psi-q_{Loss,2}^\psi)\right].
\end{aligned}
\]
The second term is an expectation of a product, not a product of
expectations. Endpoint correlation can associate the portion passed to block 2 with the direction of the fourth
endpoint's comparison. For whole-contribution rules, $r_2^\psi$ is the
probability that the entire comparison passes to block 2. For fractional
rules, it is the expected portion of the original comparison that passes to block 2.

\begin{table}[!htbp]
\centering\small
\setlength{\tabcolsep}{3pt}
\caption{Simulation 2: Expected contributions in the two-block
configuration with
$\boldsymbol\tau=(0.4,0.4,0.4,-0.8)$.
Here $\nu_b$ is the net-benefit contribution from block $b$.}
\label{tab:sim2-two-block-details}
\begin{adjustbox}{max width=\linewidth}
\begin{tabular}{@{}lrrrrrrr@{}}
\toprule
Rule & $p_{Win}$ & $p_{Loss}$ & $p_{Tie}$
& $r_2$ & $\nu_1$ & $\nu_2$ & MCSE(log CPWR) \\
\midrule
ALL  & 0.2911 & 0.5279 & 0.1810 & 0.7756 & +0.1242 & -0.3610 & 0.00163 \\
DOM  & 0.4970 & 0.4232 & 0.0799 & 0.3493 & +0.2491 & -0.1753 & 0.00148 \\
RMAJ & 0.5787 & 0.3832 & 0.0381 & 0.1687 & +0.2839 & -0.0884 & 0.00147 \\
SMAJ & 0.5065 & 0.4189 & 0.0747 & 0.3280 & +0.2559 & -0.1683 & 0.00148 \\
COIF & 0.5110 & 0.4271 & 0.0619 & 0.2661 & +0.2097 & -0.1258 & 0.00107 \\
ROT  & 0.6220 & 0.3731 & 0.0049 & 0.0220 & +0.2607 & -0.0118 & 0.00120 \\
\bottomrule
\end{tabular}
\end{adjustbox}
\par\smallskip
\begin{minipage}{0.97\linewidth}\footnotesize
The CPWR for each row is $p_{Win}/p_{Loss}$ and CPNB is
$\nu_1+\nu_2$. Reported MCSEs quantify reference-sample
uncertainty on the log-CPWR scale.
\end{minipage}
\end{table}

Under ALL, the first block contributes $\nu_1=0.1242$ to
population net benefit, but the lower-priority endpoint contributes
$\nu_2=-0.3610$, giving final CPNB $-0.2368$ and CPWR $0.5515$.
Under ROT, the corresponding contributions are $0.2607$ and
$-0.0118$, giving CPNB $0.2489$ and CPWR $1.6672$.
The lower-priority endpoint evaluates only the remaining portion. Its influence is thus much greater under ALL than ROT.

The scripts use the shared \texttt{win\_funcs.R} functions
\texttt{reduce\_coi\_block()} and
\texttt{propagate\_coi\_blocks()} to obtain each rule's pairwise
allocations. The population approximations use common reference pairs
across rules, but the two scenarios are drawn separately.

\section{Worked Examples}\label{app:worked-examples}

The BestAIR example starts with observed-scale improvements for a hypothetical
pair. The propagation examples trace the contribution reaching each block, and
the final UDCA example averages the resulting contributions over the trial
sample. The same calculations apply to preference-reconciled blocks.

\subsection{From Outcomes to Within-Block Contributions: BestAIR}\label{app:bestair-rules}

\begin{example}{Within-Block Comparison Profile: BestAIR Application}{win-probability}
Consider a hypothetical treated--control pair $(i,j)$ in the BestAIR application, with a single highest-priority endpoint followed by a co-priority block of three sleep-related outcomes:
\begin{equation*}
\begin{aligned}
\mathcal{G}_1 &= \{\text{24-hour SBP improvement}\},\\
\mathcal{G}_2 &= \{\text{ESS improvement},
         \text{Sleep Disturbance improvement},\\
    &\qquad \text{Sleep-Related Impairment improvement}\}.
\end{aligned}
\end{equation*}

Suppose the SBP comparison is inconclusive, so the full contribution reaches the
sleep block. Larger improvements are favorable. In the order ESS, sleep
disturbance (SD), and sleep-related impairment (SRI), the two patients'
improvements are
\begin{equation*}
\begin{aligned}
(Y_{i,\mathrm{ESS}}^T,Y_{i,\mathrm{SD}}^T,Y_{i,\mathrm{SRI}}^T)&=(2,7,8),\\
(Y_{j,\mathrm{ESS}}^C,Y_{j,\mathrm{SD}}^C,Y_{j,\mathrm{SRI}}^C)&=(3,7,4).
\end{aligned}
\end{equation*}

With zero comparison margins, the endpoint results are
\begin{equation*}
\begin{aligned}
\phi_{\mathrm{ESS}}(Y_{i,\mathrm{ESS}}^T,Y_{j,\mathrm{ESS}}^C) &= -1,\\
\phi_{\mathrm{SD}}(Y_{i,\mathrm{SD}}^T,Y_{j,\mathrm{SD}}^C) &= 0,\\
\phi_{\mathrm{SRI}}(Y_{i,\mathrm{SRI}}^T,Y_{j,\mathrm{SRI}}^C) &= +1,
\end{aligned}
\end{equation*}
giving the within-block comparison profile
\begin{equation*}
\boldsymbol\phi_{\mathcal G_2}(i,j)=(-1,0,+1).
\end{equation*}

This is one of $3^3=27$ possible profiles.
\end{example}

\begin{example}{Whole-Contribution Rules for the BestAIR Pair}{deterministic-bestair}
One endpoint favors each patient. The opposing results prevent unanimity or
dominance, and neither patient has a majority under either reference set. Thus
\[
\psi_2^{\mathrm{all}}
=\psi_2^{\mathrm{rel-maj}}
=\psi_2^{\mathrm{simp-maj}}
=\psi_2^{\mathrm{dominance}}=(0,0,1).
\]
The full unit remains after this final block and counts as a tie.
\end{example}

\begin{example}{Co-Important Fractional Within-Block Rule: BestAIR Application}{within-block-fractional-rule}
Under COIF, ESS assigns one-third to losses and SRI assigns one-third to wins.
The remaining third corresponds to the tied SD comparison.
Thus
\begin{equation*}
\psi_2^{\mathrm{COIF}}
\{\boldsymbol\phi_{\mathcal G_2}(i,j)\}
=
\left(
\frac13,
\frac13,
\frac13
\right).
\end{equation*}

Because this is the final block, the remaining third becomes a tie. The win and loss thirds both enter estimation.
\end{example}

\subsection{Blockwise Propagation}\label{app:appendix_prop}

Consider three priority blocks
$(\mathcal G_1,\mathcal G_2,\mathcal G_3)$ containing
two, four, and one endpoints, respectively, with
comparison profiles
\[
\boldsymbol\phi_{\mathcal G_1}=(+1,0),\qquad
\boldsymbol\phi_{\mathcal G_2}=(+1,+1,-1,0),\qquad
\boldsymbol\phi_{\mathcal G_3}=(-1).
\]
These may be trial-wide blocks or the blocks obtained
for one pair through preference reconciliation. No terminal
block is included in this illustration, so $\bar B=B=3$. We hold
this block structure fixed and vary only the
within-block evaluation, using the same type of rule
at every block in each case. All six choices use
the propagation procedure above.

Under ALL and SMAJ, neither of the first two blocks meets the rule's criterion.
Treatment wins on one of two endpoints in the first block and two of four in the
second. The full contribution therefore reaches the third block, which favors
control. DOM, RMAJ, and ROT each resolve the comparison in the first block
because its only decisive endpoint favors treatment. Hence
\[
\begin{aligned}
\mathbf Q^{\mathrm{all}}=\mathbf Q^{\mathrm{simp-maj}}&=(0,1,0)^\top,\\
\mathbf Q^{\mathrm{dominance}}=\mathbf Q^{\mathrm{rel-maj}}=\mathbf Q^{\mathrm{rot}}&=(1,0,0)^\top.
\end{aligned}
\]
Although ROT permits fractional contributions, this pair contributes a full win.

With \emph{COIF}, the first block returns $(1/2,0,1/2)$.
Since $R_1=1$, half the original contribution is retained as
a win and half passes to $\mathcal G_2$, giving
$R_2=1/2$. The second block returns $(1/2,1/4,1/4)$,
so its contributions are
\[
R_2(q_{Win,2},q_{Loss,2},q_{Remain,2})
=
\frac12(1/2,1/4,1/4)
=
(1/4,1/8,1/8).
\]
Thus, $1/4$ is added to wins, $1/8$ is assigned to losses,
and the remaining $1/8$ passes to $\mathcal G_3$.
The final endpoint favors control, assigning this
remaining portion to losses. The final contribution vector is
\[
\begin{aligned}
\mathbf Q^{\mathrm{COIF}}
&=(1/2+1/4,\;1/8+1/8,\;0)^\top\\
&=(3/4,\;1/4,\;0)^\top.
\end{aligned}
\]

\subsection{Blockwise Propagation: A Single UDCA Pair}\label{app:propagation}

\begin{example}
{Blockwise Contributions and Propagation: UDCA Comparison}
{blockwise-credit-allocation}

Consider a hypothetical treated--control pair $(i,j)$ under the UDCA endpoint structure,
\begin{equation*}
\begin{aligned}
\mathcal G_1 &= \{\text{Death}\},\\
\mathcal G_2 &= \{\text{Liver transplantation}\},\\
\mathcal G_3 &= \{\text{Varices},\ \text{Ascites},\ \text{Encephalopathy}\},\\
\mathcal G_4 &= \{\text{Histological progression},\ \text{Bilirubin doubling}\},\\
\mathcal G_5 &= \{\text{Symptom worsening}\}.
\end{aligned}
\end{equation*}

Suppose the five block profiles are
\[
(0),\qquad(0),\qquad(+1,-1,0),\qquad(-1,0),\qquad(+1).
\]
Apply COIF in the two nonsingleton blocks and use each singleton endpoint's
comparison directly. Table~\ref{tab:single-pair-propagation} tracks the
distinction between the allocation proportions
$(q_{Win,b},q_{Loss,b},q_{Remain,b})$ and the amounts assigned after
multiplication by the incoming contribution $R_{ij,b}$. For instance, block 4
receives only one-third, so its one-half loss allocation adds $1/6$ to losses.

\begin{table}[H]
\centering
\caption{Blockwise propagation of contributions for a single pair.}
\label{tab:single-pair-propagation}
\renewcommand{\arraystretch}{1.25}
\setlength{\tabcolsep}{7pt}
\resizebox{.9\linewidth}{!}{%
\begin{tabular}{ccccc|ccc}
\toprule
&
& \multicolumn{3}{c}{Normalized contributions}
& \multicolumn{3}{c}{Scaled contributions} \\
\cmidrule(lr){3-5}
\cmidrule(lr){6-8}
Block
& Incoming $R_{ij,b}$
& Win
& Loss
& Remaining
& Win
& Loss
& Forward \\
\midrule
$\mathcal G_1$
& $1$ & $0$ & $0$ & $1$
& $0$ & $0$ & $1$ \\
$\mathcal G_2$
& $1$ & $0$ & $0$ & $1$
& $0$ & $0$ & $1$ \\
$\mathcal G_3$
& $1$ & $\frac{1}{3}$ & $\frac{1}{3}$ & $\frac{1}{3}$
& $\frac{1}{3}$ & $\frac{1}{3}$ & $\frac{1}{3}$ \\
$\mathcal G_4$
& $\frac{1}{3}$ & $0$ & $\frac{1}{2}$ & $\frac{1}{2}$
& $0$ & $\frac{1}{6}$ & $\frac{1}{6}$ \\
$\mathcal G_5$
& $\frac{1}{6}$ & $1$ & $0$ & $0$
& $\frac{1}{6}$ & $0$ & $0$ \\
\bottomrule
\end{tabular}%
}
\end{table}

Summing the assigned amounts across the five blocks gives, with $\psi$ suppressed,
\begin{align*}
Q_{Win,ij}
&=
\frac13+\frac16
=
\frac12,
\\
Q_{Loss,ij}
&=
\frac13+\frac16
=
\frac12,
\\
Q_{Tie,ij}
&=
0.
\end{align*}

The pair contributes zero to net benefit because its win and loss contributions
are equal. Its tie contribution is also zero.
\end{example}

\subsection{From Pairwise Contributions to Estimates: UDCA}\label{app:udca-estimation}

\begin{example}{UDCA Contributions and Summaries}{udca-overall-copriority-contributions}

For the 86 UDCA and 84 placebo participants, there are
\begin{equation*}
86\times84=7{,}224
\end{equation*}
treated--control pairs. Let $(Q_{Win,ij},Q_{Loss,ij},Q_{Tie,ij})$ denote the final allocation for pair $(i,j)$. The expected win, loss, and tie contributions are estimated by the pairwise averages
\small
\begin{equation*}
\widehat p_{Win}
=
\frac{1}{7224}\sum_{i,j}Q_{Win,ij},
\quad
\widehat p_{Loss}
=
\frac{1}{7224}\sum_{i,j}Q_{Loss,ij},
\quad
\widehat p_{Tie}
=
\frac{1}{7224}\sum_{i,j}Q_{Tie,ij}.
\end{equation*}
\normalsize
Using COIF within-block rules in the complications and progression blocks gives
\begin{equation*}
(\widehat p_{Win},\widehat p_{Loss},\widehat p_{Tie})
=
(0.3094,0.1586,0.5320),
\end{equation*}
which sums to one. Thus, 30.9\% of the total pairwise comparison contribution favors UDCA, 15.9\% favors placebo, and 53.2\% remains tied.

These percentages describe shares of the total contribution. An individual pair
can contribute to more than one category.

Using these rounded estimates,
\begin{equation*}
\begin{aligned}
\widehat{\operatorname{CPWR}}&\approx0.3094/0.1586\approx1.951,\\
\widehat{\operatorname{CPNB}}&\approx0.3094-0.1586\approx0.151,\\
\widehat{\operatorname{CPWO}}&\approx\frac{0.3094+0.5320/2}{0.1586+0.5320/2}\approx1.355.
\end{aligned}
\end{equation*}
The reported CPWR 95\% interval is $(1.163,3.275)$, with two-sided Wald $p=0.0114$. Table~\ref{tab:udca_contributions} compares the estimated expected contributions and resulting summaries for the three rules shown here.

\begin{table}[H]
\centering\small\sffamily
\caption{UDCA estimated expected contributions and co-priority win statistics. RMAJ: relative majority; COIF: co-important fractional within-block evaluation rule. Only these three rules are tabulated in this worked example.}
\label{tab:udca_contributions}
\begin{tabular}{lrrrrrr}
\toprule
Within-block rule & $\widehat p_{Win}$ & $\widehat p_{Loss}$ & $\widehat p_{Tie}$ & $\widehat{\operatorname{CPWR}}$ & $\widehat{\operatorname{CPNB}}$ & $\widehat{\operatorname{CPWO}}$\\
\midrule
All  & $0.2060$ & $0.1420$ & $0.6520$ & $1.450$ & $0.064$ & $1.137$\\
RMAJ & $0.4186$ & $0.1784$ & $0.4030$ & $2.346$ & $0.240$ & $1.632$\\
COIF & $0.3094$ & $0.1586$ & $0.5320$ & $1.951$ & $0.151$ & $1.355$\\
\bottomrule
\end{tabular}
\end{table}

Of the three rules, ALL leaves the largest tie contribution, RMAJ the smallest,
and COIF an intermediate share.
\end{example}

\section{Data Examples: Data Preparation}\label{app:data-preparation}

\paragraph{BestAIR.}
Baseline and six-month records are linked by participant identifier. Eligibility requires both visits, valid pooled treatment assignment, and all eight baseline/six-month measurements for the four outcomes.

\paragraph{UDCA.}
The long-form records are aligned by participant identifier, requiring one valid time/event record per endpoint and consistent treatment assignment. The 170 participants contribute $170\times8=1{,}360$ endpoint records. Participants, not endpoint records, are the independent sampling units. Censored and zero-time records are retained as valid observations.

\section{Reference Sets, Endpoint Weights, and Within-Block Evaluation Rules}
\label{app:weighted-voting}

Co-priority determines which endpoints are evaluated together. Within a block,
the \emph{reference set} specifies whether all endpoints or only decisive
comparisons count toward an evaluation. \emph{Endpoint weights} specify their
relative influence, and a \emph{threshold} specifies the support needed for a
whole-contribution decision. Section~\ref{sec:3.2rules} treats endpoints as
co-important. Here we allow unequal weights within the same priority block.

We suppress the indices of a fixed treated--control pair. Its blocks may be
shared or preference-reconciled and may include a terminal block. In either
case, the allocation proportions $(q_{Win,b},q_{Loss,b},q_{Remain,b})$ sum to
one. Of the contribution $R_b$ entering block $b$, propagation retains
$R_bq_{Win,b}$ as wins and $R_bq_{Loss,b}$ as losses and passes $R_bq_{Remain,b}$
onward. Any remainder after the final block becomes a tie.

\subsection{All Endpoints versus Decisive Comparisons}
\label{app:reference-sets}

For a block of $m_b$ endpoints, write
\[
\begin{aligned}
u_b&\coloneqq\frac{n_{Win,b}}{m_b},&
v_b&\coloneqq\frac{n_{Loss,b}}{m_b},\\
t_b&\coloneqq\frac{n_{Tie,b}}{m_b},&
r_b&\coloneqq u_b+v_b=1-t_b.
\end{aligned}
\]
Here $u_b$, $v_b$, and $t_b$ are the proportions favoring treatment, favoring
control, and tied or inconclusive. The lowercase $r_b$ measures the decisive
fraction within the block. The uppercase $R_b$ measures the contribution
reaching it.

COIF uses $(u_b,v_b,t_b)$ directly. ROT normalizes by the decisive fraction,
\begin{equation}\label{eq:rotation_coif_normalization}
\psi_b^{\mathrm{rot}}
=\left(\frac{u_b}{r_b},\frac{v_b}{r_b},0\right),
\qquad r_b>0.
\end{equation}
If $r_b=0$, both rules return $(0,0,1)$.

Simple majority assigns a win when $u_b>1/2$. Relative majority assigns a win
when $r_b>0$ and $u_b/r_b>1/2$, equivalently $u_b>v_b$. Interchanging $u_b$ and
$v_b$ gives the loss criteria.

\[
\begin{array}{c|cc}
&\text{All endpoints}&\text{Decisive comparisons}\\ \hline
\text{Allocate proportions}&\text{COIF}&\text{Rotation}\\
\text{Apply strict majority}&\text{Simple majority}&\text{Relative majority}
\end{array}
\]

When every endpoint is decisive, the two reference sets coincide. When none is
decisive, all four rules pass the full contribution onward.

\subsection{Introducing Endpoint Weights into a Valid Rule}
\label{app:general-weighting}

For endpoint $m$ in block $b$, specify weights satisfying
\begin{equation}\label{eq:voting_weights}
w_{bm}\geq0,\qquad \sum_{m\in\mathcal G_b}w_{bm}=1.
\end{equation}
Unequal weights, such as $(1/2,1/3,1/6)$, allow endpoints to differ in influence
while they are evaluated together. Each weighted extension must recover its
co-important counterpart when $w_{bm}=1/m_b$.

A weighted rule must give the same result under simultaneous permutation of
endpoint comparisons and their associated weights. Permuting comparisons alone
can change the result. Patient-reversal symmetry remains a separate requirement:
exchanging patients must interchange wins and losses and preserve the remaining
proportion. Pair-specific weights, including weights derived from preferences,
therefore require a prespecified procedure symmetric in the two patients.

Define the weighted support for each category and the total decisive weight by
\begin{equation}\label{eq:weighted_support}
\begin{aligned}
W_b^w&\coloneqq\sum_{m\in\mathcal G_b}
w_{bm}\mathbf1\{\phi_m=+1\},\\
L_b^w&\coloneqq\sum_{m\in\mathcal G_b}
w_{bm}\mathbf1\{\phi_m=-1\},\\
U_b^w&\coloneqq\sum_{m\in\mathcal G_b}
w_{bm}\mathbf1\{\phi_m=0\},\\
D_b^w&\coloneqq W_b^w+L_b^w=1-U_b^w.
\end{aligned}
\end{equation}
An endpoint with zero weight remains in its block but contributes no support.
Use strictly positive weights when every endpoint should influence the
evaluation.

\subsection{Weighted Versions of the Six Rules}
\label{app:weighted-rules}

The first four rules assign the entire incoming contribution to one category.
The last two can divide it among categories.

\begin{enumerate}
\item The \emph{weighted all rule} requires all positive-weight
endpoints to favor the same patient:
\begin{equation}
\psi_b^{\mathrm{all},w}\coloneqq
\begin{cases}
(1,0,0),&W_b^w=1,\\
(0,1,0),&L_b^w=1,\\
(0,0,1),&\text{otherwise}.
\end{cases}
\end{equation}
With strictly positive weights, this recovers ALL regardless of the weight magnitudes.

\item The \emph{weighted dominance rule} requires favorable support
from at least one positive-weight endpoint and no opposing support:
\begin{equation}
\psi_b^{\mathrm{dominance},w}\coloneqq
\begin{cases}
(1,0,0),&W_b^w>0,\ L_b^w=0,\\
(0,1,0),&L_b^w>0,\ W_b^w=0,\\
(0,0,1),&\text{otherwise}.
\end{cases}
\end{equation}
As with ALL, the result depends only on which endpoints have positive weight.
With all weights positive it coincides with DOM.
\item The \emph{weighted relative majority rule} chooses the patient
with greater total decisive endpoint weight:
\begin{equation}
\psi_b^{\mathrm{rel-maj},w}\coloneqq
\begin{cases}
(1,0,0),&W_b^w>L_b^w,\\
(0,1,0),&L_b^w>W_b^w,\\
(0,0,1),&W_b^w=L_b^w.
\end{cases}
\end{equation}
For $D_b^w>0$, this requires a strict majority of decisive weight.

\item The \emph{weighted simple majority rule} requires more than
half of the total endpoint weight to favor the same patient:
\begin{equation}
\psi_b^{\mathrm{simp-maj},w}\coloneqq
\begin{cases}
(1,0,0),&W_b^w>1/2,\\
(0,1,0),&L_b^w>1/2,\\
(0,0,1),&\text{otherwise}.
\end{cases}
\end{equation}
Tied or inconclusive comparisons count toward total weight. Whenever weighted
simple majority resolves a block, weighted relative majority resolves it in the
same direction.

\item The \emph{weighted extension of COIF} assigns each endpoint's
weight directly to the category indicated by its comparison:
\begin{equation}\label{eq:weighted_share_rule}
\psi_b^{\mathrm{COIF},w}
\coloneqq(W_b^w,L_b^w,U_b^w).
\end{equation}
Endpoint $m$ accounts for $R_bw_{bm}$ of the original contribution. A decisive
result assigns that amount to wins or losses. An inconclusive result passes it
onward. Equal weights recover COIF in equation~\eqref{eq:equal_share_rule}.

\item The \emph{weighted extension of rotation} distributes the
entering contribution among decisive comparisons in proportion to
their endpoint weights:
\begin{equation}\label{eq:weighted_rotation_rule}
\psi_b^{\mathrm{rot},w}\coloneqq
\begin{cases}
\displaystyle
\left(\frac{W_b^w}{D_b^w},
      \frac{L_b^w}{D_b^w},0\right),&D_b^w>0,\\[6pt]
(0,0,1),&D_b^w=0.
\end{cases}
\end{equation}
Each decisive endpoint receives $R_bw_{bm}/D_b^w$ when $D_b^w>0$. Otherwise the
entire contribution passes onward. Equal weights recover
equation~\eqref{eq:rotation_rule} and its uniform-ordering interpretation.
Unequal weights specify the allocation directly. Equivalence to a particular
nonuniform ordering distribution requires a separate argument.
\end{enumerate}

\subsection{Proportion Threshold Rules}
\label{app:huiman_maj}

The weighted simple and relative majority rules can be
generalized by replacing their strict one-half thresholds
with a prespecified proportion threshold
$\rho_b\in(1/2,1]$. The two rules differ only in
whether support is measured relative to all endpoints
or only decisive endpoints.

The generalized weighted simple majority rule is
\begin{equation}\label{eq:proportion_threshold_rule}
\psi_b^{\mathrm{prop,SMAJ},w}\coloneqq
\begin{cases}
(1,0,0),&W_b^w\geq\rho_b,\\
(0,1,0),&L_b^w\geq\rho_b,\\
(0,0,1),&\text{otherwise}.
\end{cases}
\end{equation}
The generalized weighted relative majority rule is
\begin{equation}\label{eq:relative_proportion_threshold_rule}
\psi_b^{\mathrm{prop,RMAJ},w}\coloneqq
\begin{cases}
(1,0,0),&D_b^w>0,\ W_b^w/D_b^w\geq\rho_b,\\
(0,1,0),&D_b^w>0,\ L_b^w/D_b^w\geq\rho_b,\\
(0,0,1),&\text{otherwise}.
\end{cases}
\end{equation}
Increasing $\rho_b$ makes either rule more stringent.
The original weighted majority rules are recovered
using strict inequalities at $\rho_b=1/2$.
With equal weights, simple majority is also recovered
by the inclusive threshold
$\rho_b=(\lfloor m_b/2\rfloor+1)/m_b$.
At $\rho_b=1$, the generalized simple and relative
majority rules reduce to ALL and DOM, respectively,
on positive-weight endpoints.

\subsection{Probabilistic Interpretations of the Estimands}
\label{app:probabilistic-interpretations}

Fix the block procedure $\Gamma$ and follow-up horizon $S$, suppressing both in
$p_c^\psi$ and $h_c^\psi$. Let $\mathbf O^T$ and $\mathbf O^C$ be independent
patient records, including preferences whenever used to construct blocks or
weights.
Conditional on these records, define an auxiliary result
$C^\psi\in\{Win,Loss,Tie\}$. At each reached block, draw one of three actions: stop with a win,
stop with a loss, or continue. The corresponding probabilities are $(q_{Win,b},q_{Loss,b},q_{Remain,b})$,
with draws independent across blocks given the pair. If the draw is to
continue at the final block, including any terminal tiebreaker, record a tie.

Conditional on the pair, the probability of reaching block $b$ is
\[
R_b=\prod_{v<b}q_{Remain,v}.
\]
Thus, the probability of a win or loss at block $b$
is $R_bq_{Win,b}$ or $R_bq_{Loss,b}$, respectively.
These are precisely the contributions assigned by the
propagation procedure. Consequently,
\[
\begin{aligned}
P(C^\psi=c\mid\mathbf O^T,\mathbf O^C)
&=h_c^\psi(\mathbf O^T,\mathbf O^C),\\
P(C^\psi=c)
&=\mathbb E\left[
h_c^\psi(\mathbf O^T,\mathbf O^C)
\right]
=p_c^\psi,
\end{aligned}
\]
for $c\in\{Win,Loss,Tie\}$.

For ALL, DOM, RMAJ, and SMAJ, the conditional result at each block is
deterministic. For the two fractional rules, the same probabilities have an
endpoint-level interpretation.

\begin{enumerate}
\item \textbf{COIF.} Select one endpoint uniformly at each reached block, independently across blocks. Its result determines whether to stop or proceed, with probabilities
\[
\left(
\frac{n_{Win,b}}{m_b},
\frac{n_{Loss,b}}{m_b},
\frac{n_{Tie,b}}{m_b}
\right),
\]
for a win, a loss, or continuation, respectively.

\item \textbf{ROT.} Draw a permissible ordering uniformly and stop at the first decisive endpoint. Within the highest-priority block containing any decisive endpoints, each is equally likely to come first. With $d_b=n_{Win,b}+n_{Loss,b}$ the resulting block probabilities are
\[
\begin{cases}
\left(n_{Win,b}/d_b,\;n_{Loss,b}/d_b,\;0\right),
& d_b>0,\\
(0,0,1), & d_b=0.
\end{cases}
\]

\end{enumerate}

The weighted extensions admit analogous interpretations.
For weighted COIF
\eqref{eq:weighted_share_rule}, endpoints are selected
according to their normalized weights. For weighted
rotation \eqref{eq:weighted_rotation_rule}, selection
is restricted to decisive endpoints, with probabilities
$w_{bm}/D_b^w$ when $D_b^w>0$. Thus, weighted rotation
corresponds to weighted COIF selection conditional
on selecting a decisive endpoint. Equal weights
recover the respective uniform constructions.

\end{document}